\documentclass[
  aps,
  pre,
  preprint,
  superscriptaddress,
  nofootinbib,
  longbibliography
]{revtex4-2}

\usepackage{amsmath,amssymb,mathtools,bm}
\usepackage{amsthm}
\usepackage{graphicx}
\usepackage{booktabs}
\usepackage{array}[=2016-10-06]
\usepackage{xcolor}
\usepackage{tikz}
\usepackage{aliascnt}
\usepackage{placeins}
\usepackage{hyperref}
\usepackage[nameinlink,noabbrev]{cleveref}

\definecolor{stratateal}{RGB}{17,138,138}
\definecolor{stratared}{RGB}{180,35,35}

\newcommand{\Nodes}{\mathcal{V}}
\newcommand{\Edges}{\mathcal{E}}

\newcommand{\UU}{\mathrm{UU}}

\newcommand{\UUGraphs}{\mathfrak{G}_{\UU}}

\newcommand{\epsUU}{\varepsilon_{\UU}}

\newcommand{\Prob}{\mathbb{P}}
\newcommand{\E}{\mathbb{E}}
\newcommand{\ind}{\mathbf{1}}

\newtheorem{theorem}{Theorem}
\newaliascnt{proposition}{theorem}
\newtheorem{proposition}[proposition]{Proposition}
\aliascntresetthe{proposition}
\newaliascnt{lemma}{theorem}
\newtheorem{lemma}[lemma]{Lemma}
\aliascntresetthe{lemma}
\newaliascnt{corollary}{theorem}
\newtheorem{corollary}[corollary]{Corollary}
\aliascntresetthe{corollary}
\theoremstyle{definition}
\newaliascnt{definition}{theorem}
\newtheorem{definition}[definition]{Definition}
\aliascntresetthe{definition}
\newaliascnt{assumption}{theorem}

\aliascntresetthe{assumption}
\newaliascnt{example}{theorem}

\aliascntresetthe{example}
\theoremstyle{remark}
\newaliascnt{remark}{theorem}
\newtheorem{remark}[remark]{Remark}
\aliascntresetthe{remark}

\newcommand{\StrataKL}{D_{\mathrm{KL}}}
\newcommand{\StrataTV}{d_{\mathrm{TV}}}
\newcommand{\StrataGraphs}{\mathcal G_{\mathrm{UU}}(V)}
\newcommand{\StrataPositive}[1]{\left[#1\right]_+}

\crefname{theorem}{theorem}{theorems}
\crefname{proposition}{proposition}{propositions}
\crefname{lemma}{lemma}{lemmas}
\crefname{corollary}{corollary}{corollaries}
\crefname{definition}{definition}{definitions}
\crefname{assumption}{assumption}{assumptions}
\crefname{example}{example}{examples}
\crefname{remark}{remark}{remarks}
\crefname{appendix}{appendix}{appendices}
\Crefname{theorem}{Theorem}{Theorems}
\Crefname{proposition}{Proposition}{Propositions}
\Crefname{lemma}{Lemma}{Lemmas}
\Crefname{corollary}{Corollary}{Corollaries}
\Crefname{definition}{Definition}{Definitions}
\Crefname{assumption}{Assumption}{Assumptions}
\Crefname{example}{Example}{Examples}
\Crefname{remark}{Remark}{Remarks}
\Crefname{section}{Sec.}{Secs.}
\Crefname{appendix}{Appendix}{Appendices}
\Crefname{table}{Table}{Tables}
\Crefname{figure}{Fig.}{Figs.}

\begin{document}

\title{Detectability Limits of Hidden Multiplex Networks from a Single Random-Walk Trajectory}

\author{Peiyuan Sun}
\email{sunpeiyuan@buaa.edu.cn}
\affiliation{High Performance Computing Center, Beihang University, Beijing, China}

\date{\today}

\begin{abstract}
We study the detection of hidden multiplexity from a single trajectory of
physical nodes when topology and layer labels are unobserved, under a simple
random-walk null on an unknown connected undirected unweighted graph. Kernel
comparison yields a path-space relative entropy bound and a composite-null
testing lower bound. For two hard-threshold circular random geometric layers,
a common subgraph controls minimum degrees and connectivity, giving an
angular-perturbation bound without equal node-wise layer degrees. An
edge-disjoint double-five-cycle benchmark provides exact likelihood, relative
entropy, and pairwise risk. For the fixed-$K_5$ point-null subproblem with an
unknown cycle partition, we derive the exact minimax risk and its correlated
six-score Gaussian local limit at $T\rho^2\asymp1$. Against the
unknown-topology composite null, consistent detection is possible precisely when
both $T\rho^2\to\infty$ and $T(1-\rho)\to\infty$, where $\rho\in[0,1]$ is
switching persistence. Independent redraw ($\rho=0$) matches the walk on $K_5$,
whereas a frozen layer ($\rho=1$) yields a mixture of single-layer null laws;
an observable six-partition coverage-gated scan achieves this criterion. In
the near-freezing window $T(1-\rho)\to b<\infty$, the composite-null minimax
sum risk converges to $e^{-b/2}$, while near independent redraw it shares the
six-score Gaussian limit of the point-null problem, with matching fixed-level
optimal power frontiers in both windows. Under uniform physical
initialization, finite enumeration certifies that three moves are the shortest
trajectory allowing nontrivial composite-null discrimination for $0<\rho<1$.
Simulations and exact enumeration validate these risks and limits. The results
do not establish a matching circular-geometry threshold or identify the
physical number of layers.
\end{abstract}

\keywords{multiplex networks, random walks, identifiability, lumpability,
hidden geometry, minimax lower bounds}

\maketitle

\section{Introduction}
\label{sec:introduction}

A non-Markovian sequence of observed states can often be represented by a
Markovian process on an enlarged hidden state space.  In network dynamics, this
observation motivates the reconstruction of hidden layers from an aggregated
trajectory \cite{Lacasa2018}.  Representation, however, does not imply physical
identifiability: distinct hidden-layer systems, and even a single-layer
network, may induce the same law on the observed node sequence.

The problem considered here is deliberately information-poor.  We observe one
trajectory $X_{0:T}$ of physical node labels and optional fixed node attributes.
The topology, layer state, and even the existence of layers are unknown.  Under
the null hypothesis, $X_{0:T}$ is an unbiased simple random walk on an unknown
connected undirected unweighted graph.  Under the alternative, the walker moves
on one of several such layers and the hidden layer evolves as a Markov chain.

Existing work provides three essential but incomplete ingredients.  First,
hidden-layer and higher-order representations of non-Markovian network flows
are highly expressive \cite{Lacasa2018,Rosvall2014,Lambiotte2019}, and random-walk
dynamics on interconnected layers play a central role in multiplex navigability
and flow mapping \cite{DeDomenico2014,Edler2017}.  Second, Markov-chain
lumpability precisely characterizes when a projection remains Markov
\cite{Kemeny1960,White2000,Geiger2014}, alongside likelihood tests for
lumpability in hidden Markov models \cite{Colombi2011}.  Third, hidden
geometry and community organization are empirically related in complex and
multiplex networks \cite{Kleineberg2016,Faqeeh2018}.  None of these facts alone
answers whether physical multiplexity can be inferred from one projected
random-walk trajectory.

The distinction from Ref.~\cite{Lacasa2018} is quantitative and
null-class-specific. That work already notes that hidden-layer representations
need not be unique or minimal and discusses the independent-redraw exception
to a memory signature. We do not claim either observation as new.
Here we ask whether a test can distinguish the projected law from
\emph{every} connected UU-SRW null on the observed node set.
For the double-five-cycle model, this yields matching consistency conditions
and sharp risk limits at both independent redraw and near freezing.
These benchmark results do not establish a general physical layer-count
estimator.

M\'iguez et al.~\cite{Miguez2019} further study multilayer representations
of random sequences and Bayesian layer-number selection via nonlinear
population Monte Carlo. Their discrete model allows general stochastic
transition matrices; its representation theorem is not a uniqueness or
minimal-layer guarantee. We therefore do not claim sequence-based hidden-layer
inference as a new task. Our focus is instead uniform testing against the
specified UU-SRW null class and the benchmark's quantitative detection limits.
The Monte Carlo error rate in Ref.~\cite{Miguez2019} concerns computational
sample size, rather than a trajectory-length detectability frontier.

\paragraph*{Contributions and scope.}
Our theoretical target is compatibility with a specified single-layer
UU-SRW null, rather than unrestricted identification of physical layers.
The results fall into three groups: observational equivalence and
general comparison bounds; sharp detection limits in the double-five-cycle
benchmark; and finite-trajectory certificates with numerical validation.
The detailed contributions are as follows.
\begin{enumerate}
  \item We characterize the exact intersection between strong lumpability and
  realizability as a simple random-walk kernel on an undirected unweighted
  graph.
  \item We give a nontrivial two-layer construction, based on edge-disjoint
  five-cycles, whose projected path law is exactly that of a single-layer
  walk on $K_5$.
  \item We derive a path-level minimax lower bound in terms of the distance of
  a multiplex model to the single-layer null class.
  \item For a tractable circular random-geometric model, we connect angular
  misalignment to neighborhood symmetric difference, kernel discrepancy, and
  the resulting detectability lower bound.
  \item In the double-five-cycle benchmark, we establish a complete
  composite-null consistency criterion and an observable coverage-gated
  scan. Independent redraw and frozen layers create distinct obstructions;
  in the near-freezing window the minimax risk is asymptotically exactly
  $e^{-b/2}$, where $(T-1)(1-\rho)\to b$.
  \item For the fixed-$K_5$ null with an unknown cycle partition, we derive
  exact minimax risk and a six-dimensional correlated Gaussian local
  limit, proving a strict partition-uncertainty cost. A coverage-gating
  argument transfers this limit to the composite null near independent
  redraw.
  Exact path enumeration and trajectory simulations
  (\Cref{sec:experiments}) validate these mechanisms.
  \item We characterize the finite-trajectory composite risk, under uniform
  physical initialization, by distance to a convex hull of relabeling-averaged
  null path laws. Independently of initialization, we prove an exact
  two-move blind window: topology uncertainty removes all minimax
  discrimination even away from the persistence endpoints.
  Under uniform physical initialization, two exact finite-enumeration
  witnesses establish that three moves are the shortest nontrivial
  composite experiment for every $0<\rho<1$.
  \item We characterize optimal fixed-level power in both boundary windows.
  Near freezing the frontier is $1-(1-\alpha)e^{-b/2}$; near redraw,
  the six-score mixture gives a strict power ordering between
  backtrack-only and known-partition tests.
\end{enumerate}

The logical order is
\[
  \text{geometry}
  \longrightarrow \text{neighborhood mismatch}
  \longrightarrow \text{kernel distance}
  \longrightarrow \text{path-law distance}
  \longrightarrow \text{testing risk}.
\]
This order keeps the geometric interpretation subordinate to the statistical
identifiability question.
The sharp two-scale frontier and boundary-window optimality are the
central benchmark results; the general geometric comparison does not
establish their universality.
The geometry result is a one-sided indistinguishability certificate;
the matching detectability criterion and sharp risk limits are established
for the double-five-cycle benchmark. General topology reconstruction,
Infomap diagnostics, and physical layer-count recovery are outside the
validated scope of this paper.

\section{Observation model and inferential targets}
\label{sec:model}

Let $\Nodes=\{1,\ldots,n\}$ be the physical node set.  The observation is
\begin{equation}
  X_{0:T}=(X_0,X_1,\ldots,X_T),
  \qquad X_t\in\Nodes,
  \label{eq:observed-path}
\end{equation}
possibly together with fixed node attributes $F_i$.  Unless an explicit
attribute-to-edge generative model is introduced, the attributes are treated as
ancillary and do not identify the number of layers.

\subsection{Single-layer null}

For a connected undirected unweighted graph $G=(\Nodes,\Edges)$ with adjacency
matrix $A$ and degrees $d_i$, define its simple-random-walk kernel by
\begin{equation}
  Q_G(i,j)=\frac{A_{ij}}{d_i}.
  \label{eq:srw-kernel}
\end{equation}
The composite null hypothesis is
\begin{equation}
  \mathsf{H}_0:
  \quad X_t\ \text{is an SRW on some unknown }G\in\UUGraphs.
  \label{eq:null}
\end{equation}

\subsection{Hidden multiplex alternative}

Let $Z_t\in\{1,\ldots,K\}$ be a hidden layer state with transition matrix
$R$.  Layer $\ell$ is a connected undirected unweighted graph
$G^{(\ell)}$ with adjacency matrix $A^{(\ell)}$ and degree
$d_i^{(\ell)}$.  Under the switch-then-move convention, the supra-chain has
transition kernel
\begin{equation}
  \mathcal{P}_{(i,\ell),(j,m)}
  =R_{\ell m}\frac{A^{(m)}_{ij}}{d_i^{(m)}}.
  \label{eq:supra-kernel}
\end{equation}
The alternative is the union of these models over $K\geq2$, subject to the
regularity assumptions stated with each theorem.

For a physical node $i$ and current layer $\ell$, define the projected
one-step kernel
\begin{equation}
  r_{i\ell}(j)
  :=\sum_m\mathcal{P}_{(i,\ell),(j,m)}
  =\sum_m R_{\ell m}\frac{A^{(m)}_{ij}}{d_i^{(m)}}.
  \label{eq:projected-kernel}
\end{equation}

\subsection{Detection and its interpretation}

The primary task is to test \cref{eq:null} against the hidden multiplex
alternative. Rejection rules out the specified single-layer UU-SRW family;
it does not uniquely establish a physical multiplex explanation.
Layer-number estimation is outside the scope of this paper.
The physical layer number $K$ is not generally
identifiable because a layer may be duplicated or a hidden state may be split
without changing the law of $X_{0:T}$.

\begin{definition}[Observational equivalence]
Two models are observationally equivalent if, after matching the initial law
of $X_0$, they induce the same distribution on $X_{0:T}$ for every finite
$T$.
\end{definition}

\section{Exact observational equivalence}
\label{sec:equivalence}

\subsection{Strong lumpability specialized to physical nodes}

Partition the supra-state space by physical node:
$B_i=\{(i,1),\ldots,(i,K)\}$.  The classical strong-lumpability condition
specializes to
\begin{equation}
  r_{i\ell}(j)=r_{i\ell'}(j),
  \qquad \forall i,j,\ell,\ell'.
  \tag{L}
  \label{eq:strong-lumpability}
\end{equation}

\begin{proposition}[UU-constrained observational equivalence]
\label{prop:equivalence}
There exists a common connected undirected unweighted simple graph $G$
such that, for every physical initial distribution and every conditional
initial law of the hidden layer, the projected process is observationally
equivalent to the SRW on $G$ with that physical initial distribution
if and only if:
\begin{enumerate}
  \item condition \eqref{eq:strong-lumpability} holds, with common kernel
  $Q(i,j)$; and
  \item $Q$ satisfies
  \begin{align}
    Q(i,i)&=0, \\
    Q(i,j)>0&\Longleftrightarrow Q(j,i)>0, \\
    Q(i,j),Q(i,k)>0&\Longrightarrow Q(i,j)=Q(i,k),
  \end{align}
  while its symmetric support graph is connected.
\end{enumerate}
In that case $A_{ij}=\mathbf{1}\{Q(i,j)>0\}$ and
$Q(i,j)=A_{ij}/d_i$.
\end{proposition}

The quantifier over all hidden-layer initial distributions is essential.
Fixing one special initial distribution permits additional weakly lumpable
models and therefore enlarges the nonidentifiable class.

\subsection{A nontrivial exact counterexample}

\begin{figure}[t]
\centering
\begin{tikzpicture}[
  vtx/.style={circle,draw=black,fill=white,inner sep=1.2pt,minimum size=15pt,font=\small},
  eone/.style={draw=stratateal,line width=1.4pt},
  etwo/.style={draw=stratared,line width=1.4pt,dashed}
]
  \def\R{1.25}
  \begin{scope}[shift={(0,0)}]
    \foreach \k/\ang in {1/90, 2/18, 3/-54, 4/-126, 5/162} {
      \node[vtx] (a\k) at (\ang:\R) {$\k$};
    }
    \draw[eone] (a1)--(a2)--(a3)--(a4)--(a5)--(a1);
    \node[font=\small] at (0,-1.85) {(a) Layer $G^{(1)}$ ($C_1$)};
  \end{scope}

  \begin{scope}[shift={(5.1,0)}]
    \foreach \k/\ang in {1/90, 2/18, 3/-54, 4/-126, 5/162} {
      \node[vtx] (b\k) at (\ang:\R) {$\k$};
    }
    \draw[etwo] (b1)--(b3)--(b5)--(b2)--(b4)--(b1);
    \node[font=\small] at (0,-1.85) {(b) Layer $G^{(2)}$ ($C_2$)};
  \end{scope}

  \begin{scope}[shift={(10.2,0)}]
    \foreach \k/\ang in {1/90, 2/18, 3/-54, 4/-126, 5/162} {
      \node[vtx] (c\k) at (\ang:\R) {$\k$};
    }
    \draw[eone] (c1)--(c2)--(c3)--(c4)--(c5)--(c1);
    \draw[etwo] (c1)--(c3)--(c5)--(c2)--(c4)--(c1);
    \node[font=\small] at (0,-1.85) {(c) Projected $K_5$ SRW ($\rho=0$)};
  \end{scope}
\end{tikzpicture}
\caption{Edge-disjoint decomposition of $K_5$ into two five-cycles
(\cref{prop:c5-counterexample}). Under independent uniform layer redraw
($\rho=0$), each outgoing edge from a physical vertex is chosen with
probability $1/4$, reproducing the single-layer SRW on $K_5$ exactly.}
\label{fig:k5-factorization}
\end{figure}
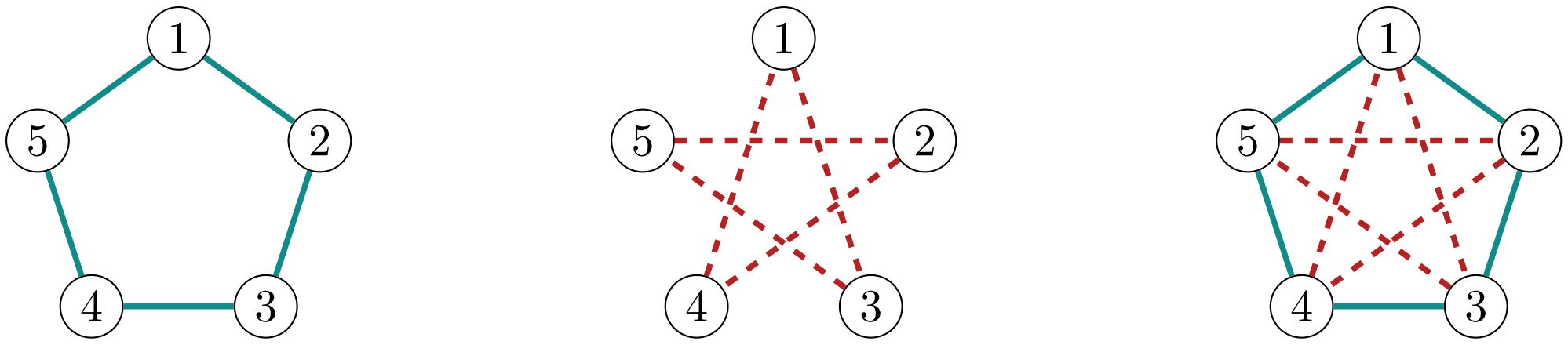

\begin{proposition}[Two distinct connected layers equivalent to $K_5$]
\label{prop:c5-counterexample}
Let
\begin{align}
  G^{(1)} &: 1-2-3-4-5-1,\\
  G^{(2)} &: 1-3-5-2-4-1,
\end{align}
and let the hidden layer be redrawn independently at every step with equal
probability, so that
\begin{equation}
  R=\begin{pmatrix}
  1/2 & 1/2\\
  1/2 & 1/2
  \end{pmatrix}.
\end{equation}
Then both layers are connected, undirected, unweighted, and edge-disjoint, yet
the projected process is exactly the SRW on $K_5$ (see \cref{fig:k5-factorization}).
\end{proposition}

\begin{corollary}[Regular-factorization construction]
\label{cor:regular-factorization}
Suppose connected spanning $d$-regular layer graphs form an edge-disjoint
factorization of a connected $D$-regular graph and the next layer is redrawn
with weights proportional to the layer degrees.  Then the projected process is
the SRW on the union graph.
\end{corollary}

\Cref{prop:equivalence,prop:c5-counterexample} separate the statistical
question from a generic memory-detection problem: even topologically distinct
layers need not leave any signature in the observed path law.

\section{Path-level testing lower bound}
\label{sec:lower-bound}

Fix the physical node set $V=\Nodes$ and write $\StrataGraphs=\UUGraphs$.
This is a finite class of connected UU simple graphs on $V$. All compared
path laws have the same physical initial law $\nu$, not necessarily
stationary; alternatively condition on a specified $X_0$. Hidden initial
laws may be arbitrary. A randomized test $\phi$ takes values in $[0,1]$.

Define a kernel-level comparison certificate
\begin{equation}
 e_G(M)=\max_{i,\ell}\StrataKL(r_{i\ell}\Vert Q_G(i,\cdot)),\qquad
 \epsUU(M)=\min_{G\in\StrataGraphs}e_G(M).
 \label{eq:certificate}
\end{equation}
An inadmissible support gives infinite KL. The minimum is attained because
$\StrataGraphs$ is finite, and it is finite because the complete graph contains every
possible projected transition and the model has no self-loops.

\begin{theorem}[Path comparison and composite-null risk]
\label{thm:testing}\label{thm:path-kl}
For every $G\in\StrataGraphs$,
\begin{equation}
 \StrataKL(P_M^{(T)}\Vert P_G^{(T)})\leq T e_G(M).
 \label{eq:pathkl}
\end{equation}
Consequently, for every test $\phi$,
\begin{equation}
 \sup_{G\in\StrataGraphs}\E_G\phi+\E_M(1-\phi)
 \geq \StrataPositive{1-\sqrt{T\epsUU(M)/2}}.
 \label{eq:risk}
\end{equation}
The inequality remains true after taking the infimum over tests. If
$\sup_{G\in\StrataGraphs}\E_G\phi\leq\alpha$, then
\begin{equation}
 \E_M\phi\leq
 \min\{1,\alpha+\sqrt{T\epsUU(M)/2}\}.
 \label{eq:power}
\end{equation}
For any alternative family $\mathcal A$, the minimax sum risk is at least
the right-hand side of \eqref{eq:risk} for each $M\in\mathcal A$.
\end{theorem}
\begin{proof}
Write $\mathcal H_t=\sigma(X_0,\ldots,X_t)$ and
$\alpha_{t\ell}=\Prob_M(Z_t=\ell\mid\mathcal H_t)$.
On $X_t=i$, the actual observed conditional transition law is
\[
 q_t(\cdot\mid\mathcal H_t)=\sum_\ell\alpha_{t\ell}r_{i\ell}.
\]
Convexity of KL in its first argument yields
\[
 \StrataKL(q_t\Vert Q_G(i,\cdot))
 \leq\sum_\ell\alpha_{t\ell}\StrataKL(r_{i\ell}\Vert Q_G(i,\cdot))
 \leq e_G(M).
\]
The path-space chain rule and the common initial law give \eqref{eq:pathkl}.
Choose $G_*$ attaining \eqref{eq:certificate}. For any $0\leq\phi\leq1$,
\[
 \E_{G_*}\phi+\E_M(1-\phi)
 =1-(\E_M\phi-\E_{G_*}\phi)
 \geq1-\StrataTV(P_M^{(T)},P_{G_*}^{(T)}).
\]
Pinsker's inequality \cite{Tsybakov2009} gives $\StrataTV\leq\sqrt{T\epsUU(M)/2}$.
The supremum over graphs dominates the term for $G_*$, establishing
\eqref{eq:risk}. The same expectation comparison gives \eqref{eq:power}.
For $\mathcal A$, its worst-case type-II error dominates that for any selected
$M\in\mathcal A$.
\end{proof}

\begin{remark}[Why a favorable null graph does not yield a uniform bound]
Let $M$ have exactly the path law of the SRW on $K_5$, so $\epsUU(M)=0$.
Fix a five-cycle $H$, and reject when the path uses an edge outside $H$.
Then $\E_H\phi=0$ and $\E_M(1-\phi)=2^{-T}$.
Thus an infimum over $G$ of the sum error can be below $1$ even when the
certificate is zero. The valid lower bound concerns a hard null graph or
worst-case type-I error, not every possible null graph.
\end{remark}

\begin{remark}[Initial mismatch and interpretation]
With different physical initial laws, add $\StrataKL(\nu_M\Vert\nu_G)$ to
\eqref{eq:pathkl}. There is no separate initial-layer KL term because layers
are marginalized. The certificate is an upper bound for a path comparison,
not the exact distance to all observationally equivalent models. Small
$T\epsUU$ certifies difficulty; large $T\epsUU$ does not certify detectability.
If the alternative contains an exactly equivalent model, its unrestricted
minimax sum risk is $1$ for every $T$.
\end{remark}

\section{Unequal-degree geometry-to-testing bound}
\label{sec:geometry}
\subsection{A deterministic union-graph lemma}
For a node $i$, let $N_1,N_2$ be two nonempty neighborhoods, and write
\[
\begin{aligned}
 d_1&=|N_1|,\quad d_2=|N_2|,\quad c=|N_1\cap N_2|,\\
 a_1&=d_1-c,\quad a_2=d_2-c,\\
 u&=|N_1\cup N_2|,\quad s=|N_1\triangle N_2|.
\end{aligned}
\]
Let $P_1,P_2$ be uniform on their respective neighborhoods, let $Q_\cup$
be uniform on their union, and put $r_p=pP_1+(1-p)P_2$.

\begin{lemma}[Union comparison without equal degrees]
\label{lem:union}
For all $p\in[0,1]$,
\begin{align}
 \StrataKL(r_p\Vert Q_\cup)
 &\leq p\log\frac{u}{d_1}+(1-p)\log\frac{u}{d_2}
 \label{eq:weightedunion}\\
 &\leq\log\frac{u}{\min(d_1,d_2)}
 \leq\log\left(1+\frac{s}{\min(d_1,d_2)}\right)
 \leq\frac{s}{\min(d_1,d_2)}.
 \label{eq:unequalunion}
\end{align}
An exact expression, with $w=p/d_1+(1-p)/d_2$, is
\begin{equation}
 \StrataKL(r_p\Vert Q_\cup)
 =cw\log(uw)
 +a_1\frac{p}{d_1}\log\frac{up}{d_1}
 +a_2\frac{1-p}{d_2}\log\frac{u(1-p)}{d_2},
 \label{eq:exactunequal}
\end{equation}
using $0\log0=0$. In addition,
\begin{equation}
 \StrataTV(P_1,P_2)=1-\frac{c}{\max(d_1,d_2)}.
 \label{eq:unequaltv}
\end{equation}
\end{lemma}
\begin{proof}
Every point in $N_m$ has likelihood ratio $u/d_m$ for $P_m$ relative to
$Q_\cup$, so $\StrataKL(P_m\Vert Q_\cup)=\log(u/d_m)$.
Convexity gives \eqref{eq:weightedunion}. Also,
$u-\min(d_1,d_2)=\max(a_1,a_2)\leq s$, and $\log(1+x)\leq x$.
The three parts of the support have probabilities $w,p/d_1,(1-p)/d_2$
under the mixture, proving \eqref{eq:exactunequal}.
Finally, $\StrataTV(P,Q)=1-\sum_j\min(P(j),Q(j))$; the common points contribute
$c/\max(d_1,d_2)$.
\end{proof}

\subsection{Circle model and boundary-shell count}
Let $\theta_i$ be i.i.d. uniform on $[0,2\pi)$, and let
$\widetilde\theta_i=\theta_i+\xi_i\pmod{2\pi}$ with
$d_{\mathbb S^1}(\xi_i,0)\leq\delta$ for every node. The perturbations may
depend on all base angles; they need not be independent or random.
Layer $1$ and layer $2$ connect distinct nodes at circular distance at most
$a$ in the base and perturbed geometries, respectively. Assume
\begin{equation}
 0<2\delta<a<\pi-2\delta,
 \label{eq:interior}
\end{equation}
and write $S_i=N_1(i)\triangle N_2(i)$.

\begin{lemma}[Complete interval count with a safe Bernstein constant]
\label{lem:shell}
Define
\[
 B_i=\sum_{j\ne i}\ind\{|d_{\mathbb S^1}(\theta_i,\theta_j)-a|
                    \leq2\delta\},\qquad
 \mu_\delta=\frac{4(n-1)\delta}{\pi}.
\]
Then $|S_i|\leq B_i$ deterministically, and, conditional on $\theta_i$,
$B_i\sim\operatorname{Bin}(n-1,4\delta/\pi)$.
For every $x>0$,
\begin{equation}
 \Prob\left\{\max_i B_i>
 \mu_\delta+\sqrt{2\mu_\delta x}+\frac{2x}{3}\right\}
 \leq ne^{-x}.
 \label{eq:shelltail}
\end{equation}
\end{lemma}
\begin{proof}
By the metric triangle inequality,
\[
 |d_{\mathbb S^1}(\widetilde\theta_i,\widetilde\theta_j)
       -d_{\mathbb S^1}(\theta_i,\theta_j)|\leq2\delta.
\]
A threshold crossing is consequently contained in the specified shell.
Given $\theta_i$, the $n-1$ distances to independent uniform angles are
independent and uniform on $[0,\pi]$. Its shell has length $4\delta$.
The binomial upper-tail inequality in \cref{sec:tools} gives a
failure probability at most $e^{-x}$ per node. A union bound gives
\eqref{eq:shelltail}; counts at different centers need not be independent.
\end{proof}

\subsection{A common subgraph controls degrees and connectivity}
Let $r=a-2\delta>0$ and let $G_-$ be the base-angle circle graph at radius
$r$. Every edge of $G_-$ belongs to both layer graphs. Put
\begin{equation}
 \mu_-=(n-1)r/\pi,\qquad
 \kappa=n\left(1-\frac{r}{2\pi}\right)^{n-1}.
 \label{eq:connectparams}
\end{equation}

\begin{theorem}[Unequal-degree circular bound with an explicit good event]
\label{thm:geometry}\label{thm:geometry-bound}
Take $\eta\in(0,1)$ and define
\begin{align}
 x&=\log(3n/\eta),\qquad
 b_\eta=\mu_\delta+\sqrt{2\mu_\delta x}+2x/3,\\
 d_\eta&=\mu_- -\sqrt{2\mu_-x}.
 \label{eq:geomconstants}
\end{align}
Suppose $d_\eta>0$. With probability at least $1-2\eta/3-\kappa$ over the
base angles, the following statements hold simultaneously for every bounded
perturbation and every two-layer transition matrix $R$:
both layers and their union are connected; all layer degrees are at least
$d_\eta$; and
\begin{equation}
 \epsUU(M)\leq\max_i
 \frac{|S_i|}{\min(d_i^{(1)},d_i^{(2)})}
 \leq\frac{b_\eta}{d_\eta}.
 \label{eq:geometrycertificate}
\end{equation}
If additionally $\kappa\leq\eta/3$, the event has probability at least
$1-\eta$. On each realization in the event, every uniformly level-$\alpha$
UU-SRW test satisfies
\begin{equation}
 \E_M\phi\leq
 \min\left\{1,\alpha+\sqrt{\frac{T b_\eta}{2d_\eta}}\right\}.
 \label{eq:geometrypower}
\end{equation}
\end{theorem}
\begin{proof}
If a base distance is at most $r$, its perturbed distance is at most
$r+2\delta=a$, proving $G_-\subseteq G^{(1)}\cap G^{(2)}$.
Conditional on $\theta_i$, $d_{G_-}(i)$ is binomial of mean $\mu_-$.
The lower-tail bound in \cref{sec:tools} and a union bound show that
all these degrees are at least $d_\eta$ except with probability $\eta/3$.
\Cref{lem:shell} bounds all shell counts by $b_\eta$ except with
probability $\eta/3$.

To control connectivity on this circular random geometric graph \cite{Penrose2003},
consider clockwise gaps between consecutive ordered base angles, including the
wrap-around gap. If every gap is at most $r$, these consecutive edges connect
$G_-$. A gap exceeding $r$ must follow some labelled node whose clockwise arc
of length $r$ contains no other node. Conditional on that node's angle, this has
probability $(1-r/(2\pi))^{n-1}$. A union bound bounds the failure by $\kappa$.
The three failures can be combined without conditioning the original angle
sampling on connectedness or degree equality.

On their joint complement, use the connected union graph in the minimum
defining $\epsUU$ and apply \cref{lem:union} node by node, for
$p=R_{\ell1}$. This proves \eqref{eq:geometrycertificate}.
\Cref{thm:testing} gives \eqref{eq:geometrypower}.
\end{proof}

\begin{remark}[Scaling and limitations]
Suppose that $\delta/a\leq q<1/2$. Suppose also that the sequence satisfies
$na/\log(n/\eta)\to\infty$. Then the certificate on this event is of order
\[
 O\left(\frac{\delta}{a}
 +\sqrt{\frac{\delta\log(n/\eta)}{na^2}}
 +\frac{\log(n/\eta)}{na}\right).
\]
Multiplying this upper bound by $T$ and obtaining $o(1)$ is sufficient
for asymptotic indistinguishability from a suitable single-layer null.
This is not a matching detection threshold. At $\delta=0$, the two graphs
are exactly identical and $\epsUU=0$ whenever their common graph is
connected; use this exact statement rather than a positive residual from a
concentration bound. A global rotation also preserves all edges, showing
that a displacement upper bound cannot supply a positive separation lower
bound. Under \eqref{eq:interior}, the pairwise union bound gives
\[
 \Prob\{G^{(1)}\ne G^{(2)}\}\leq
 \min\{1,2n(n-1)\delta/\pi\}.
\]
If boundary shells are allowed to meet $0$ or $\pi$, their length must instead
be clipped to $[0,\pi]$; the stated theorem deliberately treats the interior
case only. The result concerns hard-threshold circular graphs, not yet soft
hyperbolic graphs or a lower bound on Infomap frustration.
\end{remark}

\section{Exact double-five-cycle benchmark}
\label{sec:exact-benchmark}
\subsection{Observed likelihood and exact pairwise risk}
On $V=\{1,2,3,4,5\}$ take
\[
 C_1:1-2-3-4-5-1,\qquad C_2:1-3-5-2-4-1.
\]
Their edge sets partition $E(K_5)$. For $\rho\in[0,1]$, set
\begin{equation}
 R_\rho=\begin{pmatrix}p&1-p\\1-p&p\end{pmatrix},\qquad
 p=\frac{1+\rho}{2}.
 \label{eq:Rrho}
\end{equation}
Let $Z_0$ be uniform on the two layers, independent of $X_0\sim\nu$.
For a non-self-loop path, let $L_t$ be the cycle containing the edge
$\{X_{t-1},X_t\}$, $1\leq t\leq T$. Its layer is observable from this
edge partition. Set $m=T-1$ and
\[
 S=\sum_{t=2}^{T}\ind\{L_t=L_{t-1}\}.
\]
For $T\geq1$ denote the benchmark path law by $P_\rho^{(T)}$ and the SRW
law on $K_5$ by $P_0^{(T)}$.

\begin{theorem}[Exact likelihood, KL, affinity, and pairwise sum error]
\label{thm:exact}
For $0\leq\rho<1$,
\begin{equation}
 \frac{dP_\rho^{(T)}}{dP_0^{(T)}}
 =(1+\rho)^S(1-\rho)^{m-S},\qquad
 S\sim\begin{cases}\operatorname{Bin}(m,p),&P_\rho^{(T)},\\
                     \operatorname{Bin}(m,1/2),&P_0^{(T)}.
       \end{cases}
 \label{eq:LR}
\end{equation}
Writing $h(p)=-p\log p-(1-p)\log(1-p)$ and $f(\rho)=\log2-h(p)$,
\begin{equation}
 \StrataKL(P_\rho^{(T)}\Vert P_0^{(T)})=m f(\rho),\qquad
 \epsUU(M_\rho)=f(\rho),\qquad
 f(\rho)=\rho^2/2+\rho^4/12+O(\rho^6).
 \label{eq:exactKL}
\end{equation}
The last certificate identity also holds at $\rho=1$.
If $b_{m,q}(s)=\binom msq^s(1-q)^{m-s}$, the exact optimal pairwise sum
error is
\begin{equation}
 \inf_\phi\{\E_0\phi+\E_\rho(1-\phi)\}
 =\sum_{s=0}^{m}\min\{b_{m,1/2}(s),b_{m,p}(s)\}.
 \label{eq:exactrisk}
\end{equation}
The Hellinger affinity equals
\begin{equation}
 \sum_x\sqrt{P_\rho^{(T)}(x)P_0^{(T)}(x)}
 =A(\rho)^m,\qquad
 A(\rho)=\frac{\sqrt{1+\rho}+\sqrt{1-\rho}}{2}.
 \label{eq:affinity}
\end{equation}
The KL, affinity, and pairwise risk formulas extend continuously to
$\rho=1$, with $0\log0=0$ and the usual endpoint binomial convention.
\end{theorem}
\begin{proof}
Uniform $Z_0$ gives uniform $Z_1$. For each prescribed physical edge there
is exactly one possible layer and probability $1/2$ for choosing that
neighbor within that layer. Hence, for a specified path $x$,
\[
 P_\rho^{(T)}(x)=\nu(x_0)2^{-(T+1)}p^S(1-p)^{m-S},\qquad
 P_0^{(T)}(x)=\nu(x_0)4^{-T}.
\]
Their ratio is \eqref{eq:LR}. The persistence indicators of a symmetric
two-state chain are independent Bernoulli($p$): for any prescribed string
of indicators there is one layer string for each initial layer, with
probability equal to the product of the corresponding $p$ and $1-p$
factors. Under $K_5$, for either current node and either color of its
incoming edge, two of the four next edges have the same color. The same
product argument gives independent Bernoulli($1/2$) indicators.
Taking the expectation of the log likelihood ratio gives the KL identity.

For the certificate, the union of the two row supports is all four other
nodes for every node. Even at $\rho=1$, this is true after taking the union
over current layers in the maximum defining $e_G$. Thus any graph with
finite $e_G$ must be $K_5$. Each row divergence to $K_5$ is $f(\rho)$.
Expansion of
$f(\rho)=\tfrac12[(1+\rho)\log(1+\rho)+(1-\rho)\log(1-\rho)]$
gives the series in \eqref{eq:exactKL}.

The likelihood ratio depends only on $S$, so the two laws have identical
conditional path distributions given $S$. Their total variation and
optimal sum error therefore reduce exactly to those of the two binomials,
proving \eqref{eq:exactrisk}. Finally, taking the $P_0$ expectation of the
square root of \eqref{eq:LR} gives \eqref{eq:affinity}.
\end{proof}

\subsection{The frozen-layer obstruction for an unknown null graph}
The simple-versus-simple formulas do not solve the composite null problem.
Let $P_{C_1}^{(T)}$ and $P_{C_2}^{(T)}$ be ordinary single-layer SRW laws
with the same physical initial law $\nu$.

\begin{proposition}[No-switch mixture and a second impossibility scale]
\label{prop:frozen}
For $0\leq\rho\leq1$, there is a path law $H_\rho^{(T)}$ such that
\begin{equation}
 P_\rho^{(T)}=p^m\frac{P_{C_1}^{(T)}+P_{C_2}^{(T)}}{2}
             +(1-p^m)H_\rho^{(T)}.
 \label{eq:mixture}
\end{equation}
For every test uniformly level $\alpha$ over $\mathcal G_{\mathrm{UU}}(V)$,
\begin{equation}
 \E_\rho\phi\leq1-(1-\alpha)p^m.
 \label{eq:frozenpower}
\end{equation}
Moreover,
\begin{equation}
 \inf_\phi\{\sup_G\E_G\phi+\E_\rho(1-\phi)\}\geq p^m.
 \label{eq:frozenrisk}
\end{equation}
At $\rho=1$, the alternative is a mixture of two single-layer null path
laws, so its composite-null minimax sum risk is exactly $1$.
\end{proposition}
\begin{proof}
The event $Z_1=Z_2=\cdots=Z_T$ has probability $p^m$, independently of the
initial physical state and within-layer neighbor choices. Conditional on
this event, $Z_1$ is uniform and the physical path is an SRW on its selected
cycle. This proves \eqref{eq:mixture}. For $p^m=1$, the second component
can be chosen arbitrarily. Each cycle belongs to the null class, so the
mixture's rejection probability is at most $\alpha$; this gives
\eqref{eq:frozenpower}. More generally let $a=\sup_G\E_G\phi$. Then
$\E_\rho(1-\phi)\geq p^m(1-a)$ and
$a+\E_\rho(1-\phi)\geq p^m+(1-p^m)a\geq p^m$.
At $\rho=1$, a constant test achieves sum risk $1$.
\end{proof}

\subsection{An observable test without the true cycle partition}
There are twelve undirected Hamiltonian cycles on five labelled nodes;
each has a Hamiltonian-cycle complement. Thus there are six unordered
partitions $\mathcal C$ of $E(K_5)$ into two five-cycles. All six can be
enumerated using node labels alone, without knowing either hidden layer.
For each $c\in\mathcal C$, color the observed edges by that partition and
compute the corresponding persistence count $S_c$. Let $E_{\mathrm{obs}}$
be the set of distinct observed undirected edges and, for $T\geq2$, define
\begin{equation}
 \phi_{T,\alpha}=\ind\left\{
 E_{\mathrm{obs}}=E(K_5),\quad
 \max_{c\in\mathcal C}S_c-\frac m2
 \geq\sqrt{\frac m2\log\frac6\alpha}\right\}.
 \label{eq:scantest}
\end{equation}
For $T<2$, use the always-accept test.

To separate uncertainty about the layer partition from uncertainty about the
null graph, first consider the point-null subproblem in which the aggregate
graph is known to be $K_5$. Assume $X_0$ is uniform on the five nodes, and let
$P_{c,\rho}^{(T)}$ denote the double-five-cycle path law for partition
$c\in\mathcal C$. Define the point-null minimax sum risk
\[
 \mathcal R_{T,\mathrm{pt}}(\rho)
 :=\inf_{\phi}\left\{
   \E_0\phi+\max_{c\in\mathcal C}\E_{c,\rho}(1-\phi)
 \right\},
 \qquad m=T-1,
\]
where tests may be randomized.

\begin{theorem}[Exact minimax risk with an unknown cycle partition]
\label{thm:unknown-partition-minimax}
For $0\leq\rho\leq1$, set
\begin{equation}
 \bar\Lambda_\rho(x)
 :=\frac16\sum_{c\in\mathcal C}
       (1+\rho)^{S_c(x)}(1-\rho)^{m-S_c(x)},
 \label{eq:mixture-likelihood}
\end{equation}
with $0^0=1$. Then
\begin{align}
 \mathcal R_{T,\mathrm{pt}}(\rho)
 &=\E_0\min\{1,\bar\Lambda_\rho(X_{0:T})\} \notag\\
 &=\frac{1}{5\,4^T}
   \sum_{\substack{x_0,\ldots,x_T\in V\\
                   x_{t-1}\ne x_t,\ 1\leq t\leq T}}
   \min\!\left\{1,\frac16\sum_{c\in\mathcal C}
       (1+\rho)^{S_c(x)}(1-\rho)^{m-S_c(x)}\right\}.
 \label{eq:unknown-partition-risk}
\end{align}
Moreover, for $\rho>0$,
\begin{equation}
 \sum_{s=0}^{m}\min\!\left\{
   \binom ms2^{-m},\binom ms\left(\frac{1+\rho}{2}\right)^s
                            \left(\frac{1-\rho}{2}\right)^{m-s}
 \right\}
 \leq \mathcal R_{T,\mathrm{pt}}(\rho)
 \leq \min\left\{1,7\exp\left(-\frac{m\rho^2}{8}\right)\right\}.
 \label{eq:unknown-partition-risk-bounds}
\end{equation}
Consequently, the point-null detection boundary is $m\rho^2\asymp1$:
the minimax risk tends to one if $m\rho_T^2\to0$, and to zero if
$m\rho_T^2\to\infty$. More precisely, let
$Z=(Z_c)_{c\in\mathcal C}$ be centered Gaussian with
\begin{equation}
 \operatorname{Cov}(Z_c,Z_d)=
 \begin{cases}1,&c=d,\\1/5,&c\ne d.\end{cases}
 \label{eq:partition-score-covariance}
\end{equation}
If $\sqrt m\rho_T\to a\in[0,\infty)$, then
\begin{equation}
 \mathcal R_{T,\mathrm{pt}}(\rho_T)\longrightarrow
 \mathcal L_6(a):=\E\min\left\{1,
  \frac16\sum_{c\in\mathcal C}\exp(aZ_c-a^2/2)\right\}
 \geq 2\Phi(-a/2)>0.
 \label{eq:unknown-partition-local-limit}
\end{equation}
Equivalently, $Z_c=G_0/\sqrt5+2G_c/\sqrt5$, where $G_0$ and the six
$G_c$ are independent standard normal variables.
\end{theorem}
\begin{proof}
For a fixed partition $c$, the likelihood ratio relative to the $K_5$ walk
is the summand in \eqref{eq:mixture-likelihood} by \eqref{eq:LR}; at
$\rho=1$ the same expression follows by continuity with the stated endpoint
convention. Thus $\bar\Lambda_\rho$ is the likelihood ratio of
the uniform mixture over the six alternatives. The permutation group on five
nodes preserves the $K_5$ null and acts transitively on $\mathcal C$.
Therefore the Neyman--Pearson test of the null against this mixture can be
chosen invariant, giving the same miss probability for every $c$. Its
mixture risk is consequently the minimax risk, which proves the first
identity. Under the stationary $K_5$ law every admissible node path has
probability $1/(5\,4^T)$, yielding the finite sum.

For any fixed $c$, $S_c$ is sufficient for the pair $(P_0,P_{c,\rho})$ and
has laws $\operatorname{Bin}(m,1/2)$ and
$\operatorname{Bin}(m,(1+\rho)/2)$, respectively. The optimal pairwise
sum error therefore gives the lower bound in \eqref{eq:unknown-partition-risk-bounds}.
For the upper bound, reject when
$\max_{c\in\mathcal C}S_c\geq m(1/2+\rho/4)$. Under the null, each
$S_c\sim\operatorname{Bin}(m,1/2)$; under alternative $c$, its own count
is $\operatorname{Bin}(m,(1+\rho)/2)$. Hoeffding's inequality and a union
bound over six partitions bound the type-I error by
$6e^{-m\rho^2/8}$ and the worst-case type-II error by
$e^{-m\rho^2/8}$.

It remains to prove the exact local limit.  Give the edges of partition $c$
colors $y_c(e)\in\{-1,1\}$ and set
\[
 U_{t,c}=y_c(\{X_{t-2},X_{t-1}\})
         y_c(\{X_{t-1},X_t\}),\qquad 2\leq t\leq T.
\]
Then $2S_c-m=\sum_{t=2}^T U_{t,c}$.  Conditional on the preceding directed
edge, two of the four possible next edges have the same $c$-color and two
have the opposite color.  Thus the six-dimensional vector $U_t$ is a
bounded martingale difference under $P_0$.

The action of node permutations on the six complementary cycle partitions
is two-transitive. Indeed, a rotation of a fixed five-cycle has two
five-edge orbits in $K_5$: that cycle and its complement. Its only fixed
partition is therefore the original partition; the other five partitions
form one orbit under this order-five rotation. Together with transitivity
on all six partitions, this proves two-transitivity. Thus
$\E_0(U_{t,c}U_{t,d})$ has one common value for
$c\ne d$.  For a backtrack, which has probability $1/4$,
$\sum_cU_{t,c}=6$.  For two distinct adjacent edges, exactly two of the six
partitions give the same color, so $\sum_cU_{t,c}=-2$.  Therefore
\[
 \E_0\left(\sum_cU_{t,c}\right)^2
 =\frac14\,6^2+\frac34\,(-2)^2=12.
\]
Since each diagonal variance is one, $12=6+30r$ gives the off-diagonal
covariance $r=1/5$.  The finite-state ergodic theorem for the conditional
quadratic variation applies to the directed-edge chain
$D_t=(X_{t-1},X_t)$. Under the $K_5$ null this chain is irreducible,
has the uniform stationary law on its 20 states, and is aperiodic:
an edge state can return in both two steps (a backtrack) and three
steps (a triangle). The conditional covariance of $U_t$ is a bounded
function of $D_{t-1}$, whose time average therefore converges to the
stationary covariance computed above. Bounded increments give the
Lindeberg condition. The multivariate martingale central limit theorem
then yields
\begin{equation}
 \left(\frac{2S_c-m}{\sqrt m}\right)_{c\in\mathcal C}
 \ \Rightarrow\ Z
 \label{eq:partition-score-clt}
\end{equation}
with covariance \eqref{eq:partition-score-covariance}.

More explicitly, the exact log likelihood is
$\operatorname{arctanh}(\rho_T)(2S_c-m)
 +(m/2)\log(1-\rho_T^2)$.
Since $2S_c-m=O_{P_0}(\sqrt m)$ and $\rho_T=O(m^{-1/2})$,
the expansion errors are
$O_{P_0}(\sqrt m\,\rho_T^3+m\rho_T^4)=o_{P_0}(1)$.
Thus, uniformly over the six partitions, Taylor expansion gives
\[
 \log\Lambda_{c,\rho_T}
 =\rho_T(2S_c-m)-\frac{m\rho_T^2}{2}+o_{P_0}(1).
\]
Hence the mixture likelihood in \eqref{eq:mixture-likelihood} converges in
distribution to the average inside \eqref{eq:unknown-partition-local-limit}.
Because $z\mapsto\min\{1,z\}$ is bounded and continuous on
$[0,\infty)$, the exact risk identity implies the asserted convergence.
The pairwise overlap limit is $2\Phi(-a/2)$, so
\eqref{eq:unknown-partition-risk-bounds} gives the final inequality.  The
two nonlocal risk bounds establish the stated point-null detection boundary.
\end{proof}

\begin{remark}
\Cref{thm:unknown-partition-minimax} fixes the null graph to $K_5$; it does
not replace \cref{cor:frontier}, which controls the larger composite class
of unknown UU graphs. In that composite problem the frozen-layer obstruction
adds the separate requirement $m(1-\rho_T)\to\infty$. The upper-bound test
in \cref{thm:unknown-partition-minimax} is tuned to a specified $\rho$ and
does not claim adaptation to an unknown persistence parameter.
\end{remark}

The local limit quantifies a strict cost of not observing the cycle
partition, even though its detection rate remains unchanged.
\begin{corollary}[Strict local cost of partition uncertainty]
\label{cor:local-partition-cost}
For every finite $a>0$,
\begin{equation}
 2\Phi(-a/2)<\mathcal L_6(a)<1.
 \label{eq:strict-local-cost}
\end{equation}
Moreover, as $a\downarrow0$,
\begin{equation}
 \mathcal L_6(a)=1-\frac{a}{\sqrt{6\pi}}+O(a^2),
 \qquad
 2\Phi(-a/2)=1-\frac{a}{\sqrt{2\pi}}+O(a^3).
 \label{eq:local-cost-expansion}
\end{equation}
Thus, near independent redraw, partition uncertainty reduces the
first-order improvement over the trivial sum risk by a factor $1/\sqrt3$.
\end{corollary}
\begin{proof}
Put $L_c=\exp(aZ_c-a^2/2)$ and $\bar L=6^{-1}\sum_cL_c$.
The covariance matrix in \eqref{eq:partition-score-covariance} is positive
definite, with eigenvalues $2$ and $4/5$ (the latter of multiplicity five).
Consequently $Z$ has a strictly positive density on $\mathbb R^6$.
Concavity of $f(u)=\min\{1,u\}$ gives
$f(\bar L)\geq6^{-1}\sum_cf(L_c)$.
The inequality is strict whenever some $L_c<1$ and some $L_d>1$,
an event of positive probability for every $a>0$.
Since $\E f(L_c)=2\Phi(-a/2)$, this proves the strict lower bound.
Also $\E\bar L=1$ and $\bar L>1$ on an event of positive probability;
therefore $\E f(\bar L)=1-\E(\bar L-1)_+<1$.

Let $\bar Z=6^{-1}\sum_cZ_c$, so $\operatorname{Var}(\bar Z)=1/3$.
Gaussian exponential moments and Taylor's formula give
$\E|\bar L-1-a\bar Z|=O(a^2)$ as $a\downarrow0$.
Using $\E\bar L=1$ and the Lipschitz property of absolute value,
\[
 \mathcal L_6(a)
 =1-\tfrac12\E|\bar L-1|
 =1-\tfrac a2\E|\bar Z|+O(a^2)
 =1-\frac{a}{\sqrt{6\pi}}+O(a^2).
\]
The displayed oracle expansion follows by Taylor expansion of $\Phi$.
\end{proof}

An observable baseline dispenses with enumeration of cycle partitions
altogether: it counts immediate physical backtracks.
\begin{proposition}[Exact backtrack baseline and its local efficiency]
\label{prop:backtrack-baseline}
Let $B=\sum_{t=2}^T\ind\{X_t=X_{t-2}\}$ and $m=T-1$.
Under the $K_5$ null and every double-five-cycle partition, respectively,
\begin{equation}
 B\sim\operatorname{Bin}(m,1/4),\qquad
 B\sim\operatorname{Bin}(m,(1+\rho)/4).
 \label{eq:backtrack-laws}
\end{equation}
For a specified $\rho$, the optimal sum risk among tests using only $B$ is
\begin{equation}
 \mathcal R_{T,B}(\rho)=
 \sum_{b=0}^m\min\left\{
  \binom mb(1/4)^b(3/4)^{m-b},
  \binom mb((1+\rho)/4)^b((3-\rho)/4)^{m-b}\right\}.
 \label{eq:backtrack-risk}
\end{equation}
If $\sqrt m\rho_T\to a\geq0$, this risk tends to
$2\Phi(-a/(2\sqrt3))$. For every finite $a>0$,
\begin{equation}
 2\Phi(-a/2)<\mathcal L_6(a)
 <2\Phi(-a/(2\sqrt3))<1.
 \label{eq:local-risk-hierarchy}
\end{equation}
Thus backtracks alone achieve the point-null detection scale
$m\rho^2\asymp1$, but do not achieve the full unknown-partition local risk
at any positive finite local signal.
\end{proposition}
\begin{proof}
Under the null, the conditional probability of an immediate return is
$1/4$ for every observed history. Under a fixed alternative partition,
the previously traversed edge identifies its layer. Returning along that
edge requires staying in that layer, with probability $(1+\rho)/2$,
and choosing its previous endpoint among two neighbors, with probability
$1/2$. Hence the conditional return probability is $(1+\rho)/4$ for every
history. Constant conditional probabilities imply independent Bernoulli
return indicators, proving \eqref{eq:backtrack-laws}, and binomial
likelihood overlap gives \eqref{eq:backtrack-risk}.
The binomial local mean shift in null standard-deviation units is
$a/\sqrt3$, giving the stated local risk by the normal likelihood limit.

For strict comparison with the full local experiment, put
$H=6^{-1}\sum_c Z_c$. Then $\operatorname{Var}(H)=1/3$ and write
$Z_c=H+W_c$, where $W$ is independent of $H$, has sum zero, and has
coordinate variance $2/3$. On the five-dimensional sum-zero subspace
its Gaussian density is strictly positive.
The full mixture likelihood and its conditional expectation given $H$ are
\[
 L=e^{aH-a^2/2}\frac16\sum_c e^{aW_c},\qquad
 \E(L\mid H)=e^{aH-a^2/6}.
\]
The latter is the likelihood ratio for a Gaussian mean shift of $H$ from
$0$ to $a/3$, so its optimal sum risk is
$2\Phi(-a/(2\sqrt3))$.
Conditional concavity of $u\mapsto\min(1,u)$ gives the non-strict
comparison. It is strict on the positive-probability interval
$a/6<H<a/2$: there, $\E(L\mid H)>1$, whereas $L<1$ for $W$ sufficiently
close to zero. Thus the conditional optimal risk is strictly below one.
Integrating proves the second strict inequality in
\eqref{eq:local-risk-hierarchy}; the first follows from
\cref{cor:local-partition-cost}. Equivalently, at finite $m$ the exact
identity
$\sum_c(2S_c-m)=8B-2m$
shows that $H$ is the Gaussian limit of the normalized backtrack count.
The binomial risk tends to one if $m\rho_T^2\to0$; a midpoint threshold
and Hoeffding's inequality give vanishing errors if
$m\rho_T^2\to\infty$.
\end{proof}

\begin{remark}
The backtrack baseline compares against the fixed $K_5$ null.
For an unknown UU graph its return probability need not be $1/4$;
therefore \eqref{eq:backtrack-laws} does not provide composite-null
calibration. Its role is to distinguish a simple observable memory
statistic from the optimal six-partition mixture test within the same
controlled benchmark.
\end{remark}

The finite sum in \eqref{eq:unknown-partition-risk} is also explicitly
solvable for the first two nontrivial path lengths.  These cases provide
short-trajectory checks that retain the uncertainty over all six cycle
partitions.

\begin{corollary}[Exact short-trajectory risks]
\label{cor:short-trajectory-risk}
In the fixed-$K_5$ point-null problem of
\cref{thm:unknown-partition-minimax}, where $T$ counts physical moves,
\begin{align}
 \mathcal R_{2,\mathrm{pt}}(\rho)&=1-\frac{\rho}{4},
 \label{eq:short-risk-two}\\
 \mathcal R_{3,\mathrm{pt}}(\rho)&=1-\frac{3\rho}{8}
                                  +\frac{\rho^2}{16}.
 \label{eq:short-risk-three}
\end{align}
For comparison, if the true cycle partition is supplied to the test, the
corresponding pairwise risks are $1-\rho/2$ and
$1-\rho/2-\rho^2/4$, respectively.  Thus partition uncertainty is already
strictly costly for every $\rho>0$ at these path lengths.
\end{corollary}
\begin{proof}
For a partition $c$, give each edge $e$ a color
$y_c(e)\in\{-1,1\}$ according to its hidden cycle.  Averaging uniformly over
the six partitions gives
\begin{equation}
 \frac16\sum_{c\in\mathcal C}y_c(e)y_c(f)
 =\begin{cases}
    1, & e=f,\\
   -1/3, & e\ne f\text{ share a vertex},\\
    1/3, & e\text{ and }f\text{ are disjoint}.
  \end{cases}
 \label{eq:edge-color-average}
\end{equation}
Indeed, among the $45$ unordered pairs of distinct edges of $K_5$, each
partition has $20$ same-color pairs.  Node permutations are transitive on
the $30$ adjacent edge pairs and on the $15$ disjoint edge pairs.  Counting
within one partition and multiplying by six shows that respectively $10$
adjacent pairs and $10$ disjoint pairs have the same color on average,
which proves \eqref{eq:edge-color-average}.

For $T=2$, the two traversed edges coincide with null probability $1/4$;
otherwise they are distinct and adjacent.  Their mixture likelihood ratios
are therefore $1+\rho$ and $1-\rho/3$.  Substitution into
$\E_0\min\{1,\bar\Lambda_\rho\}$ gives
\[
 \frac14+\frac34\left(1-\frac\rho3\right)=1-\frac\rho4.
\]

For $T=3$, write $e_t=\{X_{t-1},X_t\}$.  Expanding the two persistence
factors in \eqref{eq:mixture-likelihood}, and then using
\eqref{eq:edge-color-average}, gives the four path classes in
\cref{tab:short-path-classes}.  The class probabilities count the
$4^3$ possible continuations from any initial node under the $K_5$ walk.
\begin{table}[t]
 \caption{Path-shape enumeration for three physical moves under the $K_5$
 null.  The last column is the likelihood ratio averaged over the six hidden
 cycle partitions.}
 \label{tab:short-path-classes}
 \centering
 \begin{tabular}{@{}lcc@{}}
  \toprule
  Path class & Null probability & $\bar\Lambda_\rho$ \\
  \midrule
  Two immediate backtracks & $1/16$ & $1+2\rho+\rho^2$ \\
  Exactly one immediate backtrack & $6/16$ & $1+2\rho/3-\rho^2/3$ \\
  No backtrack, $X_3=X_0$ & $3/16$ & $1-2\rho/3-\rho^2/3$ \\
  Four distinct nodes & $6/16$ & $1-2\rho/3+\rho^2/3$ \\
  \bottomrule
 \end{tabular}
\end{table}
For $0\leq\rho\leq1$, the first two likelihood ratios are at least one
and the last two are at most one.  Consequently,
\begin{align*}
 \mathcal R_{3,\mathrm{pt}}(\rho)
 &=\frac7{16}
   +\frac3{16}\left(1-\frac{2\rho}{3}-\frac{\rho^2}{3}\right)
   +\frac6{16}\left(1-\frac{2\rho}{3}+\frac{\rho^2}{3}\right)\\
 &=1-\frac{3\rho}{8}+\frac{\rho^2}{16}.
\end{align*}
Finally, inserting $m=1$ and $m=2$ into the binomial overlap formula
\eqref{eq:exactrisk} gives the two known-partition values.
\end{proof}

\begin{theorem}[Uniform level and a finite-sample power bound]
\label{thm:scan}
For every $\alpha\in(0,1)$ and every unknown connected UU graph on five
nodes, $\E_G\phi_{T,\alpha}\leq\alpha$. This also holds for every physical
initial law. For any double-five-cycle partition and $0\leq\rho<1$, if
$m\rho/2>\sqrt{(m/2)\log(6/\alpha)}$, then
\begin{align}
 \E_\rho(1-\phi_{T,\alpha})
 &\leq\exp\left[-\frac2m\left(
 \frac{m\rho}{2}-\sqrt{\frac m2\log\frac6\alpha}\right)^2\right]
 \notag\\
 &\quad+10\exp\left[-\frac{1-\rho}{256}
                        \left\lfloor\frac T4\right\rfloor\right].
 \label{eq:scanpower}
\end{align}
The right-hand side may be clipped at $1$.
\end{theorem}
\begin{proof}
If $G\ne K_5$, an edge is missing, so the full-edge-coverage gate is never
passed. If $G=K_5$, each $S_c$ has distribution $\operatorname{Bin}(m,1/2)$.
Hoeffding's inequality bounds its upper tail by $\alpha/6$ at the stated
threshold. Union over six partitions proves uniform level; their statistics
need not be independent. Under the alternative the true partition is
among the six, and its statistic is $\operatorname{Bin}(m,p)$. Its lower-tail
bound gives the first term of \eqref{eq:scanpower}.

For the coverage term, fix any target edge $e$ belonging to layer $j$.
From any hidden state whose layer is $j$, follow within that five-cycle a
path of length at most two to an endpoint of $e$, then traverse $e$.
The probability of this prescribed path is at least $(p/2)^3\geq1/64$.
From a state in the other layer, switch to $j$ on the first step and take
a specified neighbor. From there, the same construction takes at most
three more steps. Its probability is at least
\[
 \frac{1-p}{2}(p/2)^3\geq\frac{1-p}{128}
 =\frac{1-\rho}{256}.
\]
Shorter prescribed paths only increase these lower bounds. Therefore the
probability of hitting $e$ in the next four steps, conditional on any
history (and then averaged over its hidden-state posterior), is at least
$(1-\rho)/256$. Iterating over four-step blocks and taking a union bound
over ten target edges gives the second term in \eqref{eq:scanpower}.
A final union bound combines failure of the true-partition statistic
with incomplete edge coverage.
\end{proof}

\begin{corollary}[Finite-sample composite-null risk sandwich]
\label{cor:composite-risk-sandwich}
For $T\geq2$, define, with the common initial law $\nu$ and uniform
independent initial layer,
\[
 \mathcal R_{T,\mathrm{comp}}(\rho)
 =\inf_\phi\left\{\sup_{G\in\StrataGraphs}\E_G\phi
                 +\max_{c\in\mathcal C}\E_{c,\rho}(1-\phi)\right\}.
\]
Let $r_m(\rho)$ be the binomial overlap in \eqref{eq:exactrisk}.
Then, for $0\leq\rho\leq1$ and $m=T-1$,
\begin{align}
 \max\{r_m(\rho),((1+\rho)/2)^m\}
 &\leq \mathcal R_{T,\mathrm{comp}}(\rho) \notag\\
 &\leq\min\left\{1,\,
 7e^{-m\rho^2/8}
 +10e^{-(1-\rho)\lfloor T/4\rfloor/256}\right\}.
 \label{eq:composite-risk-sandwich}
\end{align}
The constants are conservative; the bounds match consistency scales,
not a sharp finite-sample risk or leading constant.
\end{corollary}
\begin{proof}
Restricting the null to $K_5$ and the alternative to one partition gives
$r_m(\rho)$ as a lower bound. The no-switch mixture gives the second
lower bound for that same partition by \cref{prop:frozen}.
For the upper bound, use the observable test that rejects when all ten
edges have been seen and
$\max_c S_c\geq m(1/2+\rho/4)$.
Every proper null graph fails the coverage gate identically. Under
$K_5$, a union bound and Hoeffding give size at most $6e^{-m\rho^2/8}$.
Under each alternative, its own count has mean $m(1+\rho)/2$;
the statistic failure probability is at most $e^{-m\rho^2/8}$.
The coverage failure probability is bounded as in \cref{thm:scan}.
Adding these probabilities gives the upper bound, and a constant test
always achieves sum risk one. The test is tuned to the specified $\rho$.
\end{proof}

\begin{corollary}[Complete consistency criterion for this benchmark]
\label{cor:frontier}
Let $T\to\infty$ and $\rho=\rho_T\in[0,1]$. A sequence of tests exists
with both worst-case UU-SRW type-I error and benchmark type-II error
converging to zero if and only if
\begin{equation}
 (T-1)\rho_T^2\longrightarrow\infty,
 \qquad
 (T-1)(1-\rho_T)\longrightarrow\infty.
 \label{eq:frontier}
\end{equation}
The result is uniform over the six possible hidden cycle partitions.
At a fixed level $\alpha$, these conditions also suffice for power tending
to one; the necessity stated here concerns both errors tending to zero.
\end{corollary}
\begin{proof}
For sufficiency choose a sequence $\alpha_T\downarrow0$ with
$\log(6/\alpha_T)=o(m\rho_T^2)$, for example
$\alpha_T=\exp[-\sqrt{m\rho_T^2}]$. The two terms in \eqref{eq:scanpower}
then vanish under \eqref{eq:frontier}, and the size bound tends to zero.
This establishes existence; the chosen tuning uses the specified
separation sequence and is not claimed to adapt to every unknown rate.
At any fixed $\alpha$, the same power calculation applies.

For necessity, composite-null sum risk dominates simple-null sum risk
against $K_5$. If $A$ denotes affinity, Cauchy--Schwarz gives
$\StrataTV\leq\sqrt{1-A^2}$ (\cref{sec:tools}). Thus
\[
 \inf_\phi\{\sup_G\E_G\phi+\E_\rho(1-\phi)\}
 \geq1-\sqrt{1-A(\rho)^{2m}}.
\]
If $m\rho_T^2$ fails to diverge, take a subsequence on which it is bounded.
On it, $\rho_T\to0$ and $\log A(\rho_T)=-\rho_T^2/8+O(\rho_T^4)$,
so $A(\rho_T)^{2m}$ stays bounded away from zero. Sum risk cannot vanish.
Likewise, if $m(1-\rho_T)$ is bounded on a subsequence, then
$p_T^m=(1-(1-\rho_T)/2)^m$ stays bounded away from zero. \Cref{prop:frozen}
precludes vanishing sum risk on that subsequence.
\end{proof}

\begin{theorem}[Point-null and composite-null equivalence near redraw]
\label{thm:sharp-redraw-limit}
Assume the common physical initial law is uniform.
For $T\geq2$ and $0\leq\rho<1$,
\begin{align}
 0&\leq \mathcal R_{T,\mathrm{comp}}(\rho)
       -\mathcal R_{T,\mathrm{pt}}(\rho)\notag\\
  &\leq\min\left\{1,\,
       10e^{-(1-\rho)\lfloor T/4\rfloor/256}\right\}.
 \label{eq:composite-point-gap}
\end{align}
Consequently, if $\sqrt{T-1}\rho_T\to a\in[0,\infty)$,
\begin{equation}
 \mathcal R_{T,\mathrm{comp}}(\rho_T)\longrightarrow\mathcal L_6(a).
 \label{eq:sharp-redraw-risk}
\end{equation}
More generally, the risk difference vanishes whenever
$T(1-\rho_T)\to\infty$.
\end{theorem}
\begin{proof}
Restricting the composite null to $K_5$ gives the nonnegative difference.
Let $\phi_{\mathrm{pt}}$ be the invariant mixture likelihood-ratio test
attaining \eqref{eq:unknown-partition-risk}, and set
$\widetilde\phi=\phi_{\mathrm{pt}}\ind\{E_{\mathrm{obs}}=E(K_5)\}$.
Under every proper null graph, $\widetilde\phi$ is identically zero.
Under $K_5$, its rejection probability is no larger than that of
$\phi_{\mathrm{pt}}$.
Under each alternative partition $c$,
\[
 \E_{c,\rho}(1-\widetilde\phi)
 \leq\E_{c,\rho}(1-\phi_{\mathrm{pt}})
       +\Prob_{c,\rho}(E_{\mathrm{obs}}\ne E(K_5)).
\]
Adding worst-case errors and using the coverage estimate in
\cref{thm:scan} proves \eqref{eq:composite-point-gap}.
The local limit then follows from
\cref{thm:unknown-partition-minimax}, since $\rho_T\to0$.
The same exponential bound proves the more general assertion.
\end{proof}

\begin{corollary}[Removing the uniform physical initialization assumption]
\label{cor:arbitrary-initial-law}
Let $\nu$ be any common physical initial law, retaining an independent
uniform initial layer. The point-null minimax risk is independent of $\nu$:
it equals the finite sum in \eqref{eq:unknown-partition-risk}, and the
mixture likelihood-ratio test remains minimax.
Consequently the point-null local limit $\mathcal L_6(a)$ and the
composite-point gap bound \eqref{eq:composite-point-gap} hold for this $\nu$.
In particular, \eqref{eq:sharp-redraw-risk} holds even for fixed initial
nodes or a sequence of common initial laws $\nu_T$.
\end{corollary}
\begin{proof}
Fix an initial node $v$. The subgroup of node permutations fixing $v$
acts transitively on the six unordered cycle partitions. Indeed, take a
permutation mapping one partition to another. A rotation of a five-cycle
of the target partition preserves both its cycle and its complementary
cycle and can map the image of $v$ back to $v$. Their composition has
the required properties.

The conditional $K_5$ null law given $X_0=v$ is invariant under this
subgroup, as is the mixture likelihood ratio. Thus its threshold test
$\phi_*=\ind\{\bar\Lambda_\rho>1\}$ has the same conditional miss probability
for all six partitions. Any permutation carrying $v$ to another node
permutes the six partitions and preserves $\bar\Lambda_\rho$.
The conditional null rejection probability and the common conditional
miss probability therefore do not depend on $v$.

For arbitrary $\nu$, the likelihood ratio against the uniform alternative
mixture is still $\bar\Lambda_\rho$ on the support of the null.
The mixture-testing lower bound applies to every test, while $\phi_*$
attains it and equalizes the six alternative errors. Averaging over $\nu$
does not change either error, proving the risk identity and its equality
to the uniform-start finite sum. Its local limit follows immediately,
including when $\nu$ varies with $T$.

Finally, gate this same test by full-edge coverage. It rejects no proper
UU-SRW null graph, and the coverage bound in \cref{thm:scan} is uniform
over initial nodes. The proof of \cref{thm:sharp-redraw-limit} therefore
applies without a uniform physical initial law.
\end{proof}

\begin{theorem}[Sharp composite-null limit near freezing]
\label{thm:sharp-frozen-limit}
Let $T\to\infty$, $m=T-1$, and
$m(1-\rho_T)\to b\in[0,\infty)$.
Under the benchmark assumptions (a common physical initial law $\nu$ and
an independent uniform initial layer),
\begin{equation}
 \mathcal R_{T,\mathrm{comp}}(\rho_T)\longrightarrow e^{-b/2}.
 \label{eq:sharp-frozen-risk}
\end{equation}
The coverage-gated scan with $\alpha_T=e^{-\sqrt m}$ attains this limit:
its worst-case null rejection probability tends to zero and its power,
uniformly over the six partitions, tends to $1-e^{-b/2}$.
Thus the no-switch lower bound is asymptotically sharp in this window,
although the general four-step coverage bound is not sharp.
\end{theorem}
\begin{proof}
Write $q_T=(1-\rho_T)/2$, and let $N$ count layer changes between
the $T$ traversed edges. Then $N\sim\operatorname{Bin}(m,q_T)$,
$S_{\mathrm{true}}=m-N$, and
$\Prob(N=0)=(1-q_T)^m\to e^{-b/2}$.
If $N=0$, complete coverage is impossible.
We show that incomplete coverage together with $N\geq1$ has probability
 tending to zero.

Let $L=\lfloor\sqrt m\rfloor$. Except on an event of probability at most
$2Lq_T+mLq_T^2$, no switch occurs in the first or last $L$ transition
positions, and no two switches are fewer than $L$ positions apart.
The first two terms follow by a union bound at the endpoints; the last
follows by a union bound over pairs of independent switch indicators.
This exceptional probability tends to zero since $mq_T$ is bounded.
On the complementary event, if $N\geq1$, there are runs of at least $L$
traversed edges in each layer.

Conditional on the layer schedule, neighbor choices remain independent
uniform choices on the selected cycles. In a fixed five-cycle, from any
node a prescribed target edge can be reached and traversed within three
steps, with probability at least $1/8$. Iteration over three-step blocks
and a union bound show that a run of length $L$ misses any cycle edge with
probability at most $5e^{-\lfloor L/3\rfloor/8}$.
Taking one run from each layer yields
\[
 \Prob(E_{\mathrm{obs}}\ne E(K_5),N\geq1)
 \leq 2Lq_T+mLq_T^2+10e^{-\lfloor L/3\rfloor/8}=o(1).
\]
Consequently full-edge coverage has probability
$1-(1-q_T)^m+o(1)$, uniformly over partitions and initial physical states.

For $\alpha_T=e^{-\sqrt m}$, the scan threshold is
$m/2+O(m^{3/4})$, whereas $S_{\mathrm{true}}=m-O_P(1)$.
Statistic failure therefore has probability $o(1)$.
By \cref{thm:scan}, the uniform null size is at most $\alpha_T$;
the gated power tends to $1-e^{-b/2}$.
The resulting sum risk is at most $e^{-b/2}+o(1)$.
The matching lower bound $(1-q_T)^m$ follows from
\cref{prop:frozen}, proving \eqref{eq:sharp-frozen-risk}.
\end{proof}

\begin{corollary}[Finite-sample remainder near freezing]
\label{cor:frozen-remainder}
Let $m=T-1\geq2$, $q=(1-\rho)/2$, and choose an integer
$1\leq L\leq\lfloor m/2\rfloor$ and $\alpha\in(0,1)$.
Set
\[
 k=\frac m2-\sqrt{\frac m2\log\frac6\alpha},
 \qquad
 D_{m,L}(q)=2Lq+mLq^2+10e^{-\lfloor L/3\rfloor/8}.
\]
If $k>0$, then, for any common physical initial law $\nu$,
\begin{align}
 0&\leq \mathcal R_{T,\mathrm{comp}}(\rho)-(1-q)^m\notag\\
 &\leq \min\left\{1-(1-q)^m,\,
       \alpha+D_{m,L}(q)+
       \Prob\{\operatorname{Bin}(m,q)>k\}\right\}.
 \label{eq:frozen-finite-remainder}
\end{align}
The binomial tail may be bounded by $\min\{1,mq/k\}$.
In addition,
$\Prob(E_{\mathrm{obs}}\ne E(K_5),N\geq1)\leq
\min\{1,D_{m,L}(q)\}$.
\end{corollary}
\begin{proof}
The schedule and cycle-coverage union bounds in
\cref{thm:sharp-frozen-limit} hold at finite $m$ and give the last assertion.
The true-partition count is $m-N$, so scan failure implies $N>k$.
The gated test therefore has type-II error at most
$(1-q)^m+D_{m,L}(q)+\Prob(N>k)$ and null size at most $\alpha$.
Combine this upper bound with the no-switch lower bound and the constant
test of sum risk one. Markov's inequality gives the stated tail bound.
\end{proof}

\begin{corollary}[Uniform approximation throughout a bounded freezing window]
\label{cor:uniform-frozen-rate}
For every fixed $B<\infty$, as $m=T-1\to\infty$,
\begin{equation}
 \sup_{0\leq b\leq B}
 \left|\mathcal R_{T,\mathrm{comp}}(1-b/m)-e^{-b/2}\right|
 =O_B\!\left(\frac{\log m}{m}\right).
 \label{eq:uniform-frozen-rate}
\end{equation}
The bound holds uniformly over the common physical initial law $\nu$.
The same coverage-gated scan with $\alpha_m=e^{-\sqrt m}$ works throughout
this window; it need not know $b$.
This is an upper bound on approximation error, not an optimal rate claim.
\end{corollary}
\begin{proof}
For sufficiently large $m$, choose $L=\lceil72\log m\rceil\leq m/2$.
Write $q=b/(2m)$ and use \cref{cor:frozen-remainder}. Uniformly for
$0\leq b\leq B$,
\[
 D_{m,L}(q)
 \leq \frac{(B+B^2/4)L}{m}+10e^{1/8}m^{-3}.
\]
For $\alpha_m=e^{-\sqrt m}$, the corresponding $k$ is at least $m/4$
eventually. Let $r=\lfloor k\rfloor+1$ and $\mu=mq\leq B/2$.
If $\mu=0$ the binomial tail is zero. Otherwise the exponential Markov
bound for a binomial variable gives
\[
 \Prob(N>k)=\Prob(N\geq r)
 \leq (e\mu/r)^r
 \leq (2eB/m)^{m/4}
\]
for sufficiently large $m$; the last base is less than one.
Thus the excess risk over $(1-b/(2m))^m$ is
$O_B(\log m/m)$, uniformly in $b$ and $\nu$.
Finally, Taylor expansion with a uniform remainder on $[0,B]$ yields
\[
 m\log(1-b/(2m))=-b/2+O_B(m^{-1}),
\]
so $(1-b/(2m))^m=e^{-b/2}+O_B(m^{-1})$.
The triangle inequality proves \eqref{eq:uniform-frozen-rate}.
All upper bounds use the same scan, while the lower bound is the
no-switch mixture bound.
\end{proof}

\begin{theorem}[Sharp level-constrained power near freezing]
\label{thm:frozen-optimal-power}
For randomized tests and a common physical initial law $\nu$, define
\[
 \beta_T^*(\alpha,\rho)
 =\sup_{\phi:\,\sup_{G\in\mathcal G_{\mathrm{UU}}(V)}
                      \E_G\phi\leq\alpha}
       \min_{c\in\mathcal C}\E_{c,\rho}\phi .
\]
For each fixed $\alpha\in(0,1)$ and $B<\infty$,
\begin{equation}
 \sup_{0\leq b\leq B}
 \left|\beta_T^*(\alpha,1-b/m)
       -\left[1-(1-\alpha)e^{-b/2}\right]\right|
 =O_B\!\left(\frac{\log m}{m}\right),\qquad m=T-1.
 \label{eq:frozen-optimal-power}
\end{equation}
The statement is uniform over $\nu$. A single test, not using $b$ or the
true partition, attains this limit throughout the bounded window.
\end{theorem}
\begin{proof}
Write $q=(1-\rho)/2$ and $w=(1-q)^m$.
The no-switch mixture in \cref{prop:frozen} gives
$\beta_T^*(\alpha,\rho)\leq1-(1-\alpha)w$.
For a matching construction, let $\epsilon_m=e^{-\sqrt m}$ and let
$\psi_m$ be the coverage-gated scan with level $\epsilon_m$.
For all sufficiently large $m$, $\epsilon_m\leq\alpha$. Set
\[
 \theta_m=\frac{\alpha-\epsilon_m}{1-\epsilon_m},
 \qquad \phi_m=\theta_m+(1-\theta_m)\psi_m .
\]
Here $\phi_m(x)$ is the conditional probability of rejection: reject
whenever the scan rejects, and otherwise reject with an independent
coin of probability $\theta_m$.
For every null graph,
\[
 \E_G\phi_m
 \leq\theta_m+(1-\theta_m)\epsilon_m=\alpha .
\]
For any $L$ and $k$ as in \cref{cor:frozen-remainder}, put
$d=D_{m,L}(q)+\Prob\{\operatorname{Bin}(m,q)>k\}$.
That proof gives $\max_c\E_{c,\rho}(1-\psi_m)\leq w+d$, and hence
\[
 \min_c\E_{c,\rho}\phi_m
 \geq1-\frac{1-\alpha}{1-\epsilon_m}(w+d).
\]
In particular the finite-sample gap from the no-switch power ceiling obeys
\begin{equation}
 0\leq1-(1-\alpha)w-\beta_T^*(\alpha,\rho)
 \leq\frac{1-\alpha}{1-\epsilon_m}(d+\epsilon_m w).
 \label{eq:frozen-power-gap}
\end{equation}
With $q=b/(2m)$ and $L=\lceil72\log m\rceil$, the estimates in
\cref{cor:uniform-frozen-rate} give $d=O_B(\log m/m)$ uniformly in $b$.
Also $w=e^{-b/2}+O_B(m^{-1})$. These bounds prove
\eqref{eq:frozen-optimal-power} with the same $\phi_m$ for all $b$.
\end{proof}

\begin{theorem}[Sharp level-constrained power near independent redraw]
\label{thm:redraw-optimal-power}
Fix $\alpha\in(0,1)$ and let $\sqrt m\,\rho_T\to a\in[0,\infty)$,
where $m=T-1$. For the composite-null optimal power defined in
\cref{thm:frozen-optimal-power}, and any common initial law $\nu_T$,
\begin{equation}
 \beta_T^*(\alpha,\rho_T)\longrightarrow\pi_6(\alpha,a).
 \label{eq:redraw-optimal-power}
\end{equation}
For $a>0$, let
\[
 W_a=\frac16\sum_{c\in\mathcal C}e^{aZ_c-a^2/2},
 \qquad
 \Prob(W_a>h_{\alpha,a})=\alpha,
\]
with $Z$ having covariance \eqref{eq:partition-score-covariance}. Then
\[
 \pi_6(\alpha,a)=\E[W_a\ind\{W_a>h_{\alpha,a}\}],
 \qquad \pi_6(\alpha,0)=\alpha .
\]
Writing $z_{1-\alpha}=\Phi^{-1}(1-\alpha)$, for every $a>0$,
\begin{equation}
 \alpha<
 \Phi(a/\sqrt3-z_{1-\alpha})
 <\pi_6(\alpha,a)
 <\Phi(a-z_{1-\alpha})<1.
 \label{eq:local-power-hierarchy}
\end{equation}
The two Gaussian powers are the limits for the backtrack-only and
known-partition tests, respectively. The attaining full-trajectory test
may use the specified $\rho_T$; no parameter-adaptation claim is made.
\end{theorem}
\begin{proof}
First fix the null graph to $K_5$ and denote the resulting optimal
worst-partition power by $\beta_{T,\mathrm{pt}}^*(\alpha,\rho)$.
The mixture likelihood-ratio test, with randomized threshold ties to
have size $\alpha$, is invariant and equalizes alternative powers.
The conditional symmetry argument in \cref{cor:arbitrary-initial-law}
applies at every threshold, not only threshold one. Thus this test
attains point-null minimax power for every common initial law.

Under the null, its likelihood ratio $\bar\Lambda_{\rho_T}$ converges
in distribution to $W_a$, by the local expansion already proved.
It is uniformly integrable: Jensen's inequality and the binomial
likelihood identity give
\[
 \E_0\bar\Lambda_{\rho_T}^{\,2}
 \leq\frac16\sum_c\E_0\Lambda_{c,\rho_T}^{\,2}
 =(1+\rho_T^2)^m=O(1).
\]
For $a>0$, $W_a$ has a continuous positive density on $(0,\infty)$.
Indeed, its representation using the independent common Gaussian $G_0$
is a positive random factor times $e^{aG_0/\sqrt5}$.
Therefore null quantiles converge to $h_{\alpha,a}$; uniform
integrability and continuity at this threshold give convergence of
the upper-tail likelihood expectation to $\pi_6(\alpha,a)$.
If $a=0$, the path KL tends to zero, so total variation tends to zero
and optimal level-$\alpha$ power tends to $\alpha$.

Gate the point-null optimal test by full-edge coverage.
Its composite-null size is at most $\alpha$, and its power loss is at
most the uniform coverage-failure bound. Hence
\[
 0\leq\beta_{T,\mathrm{pt}}^*(\alpha,\rho)
          -\beta_T^*(\alpha,\rho)
 \leq\min\{1,10e^{-(1-\rho)\lfloor T/4\rfloor/256}\}.
\]
This difference vanishes in the local redraw regime, proving
\eqref{eq:redraw-optimal-power}.

For the strict lower comparison put $H=6^{-1}\sum_cZ_c$.
The projected likelihood is
$\E(W_a\mid H)=e^{aH-a^2/6}$, with $H\sim N(0,1/3)$.
Its optimal power is $\Phi(a/\sqrt3-z_{1-\alpha})$.
The full likelihood threshold test is unique up to null sets.
Conditional on any $H$, the residual sum-zero Gaussian vector has full
support on its five-dimensional subspace and $W_a$ is unbounded above.
Consequently the full test rejects with positive conditional probability
even on a positive-probability set where the projected threshold test
accepts. The latter cannot be full-experiment optimal, giving strictness.

Each known-partition Gaussian alternative has likelihood
$e^{aZ_c-a^2/2}$ and optimal power $\Phi(a-z_{1-\alpha})$.
If the invariant mixture test attained this power, it would have to
coincide with the unique oracle threshold test for every $c$.
Distinct coordinate halfspaces cannot coincide under the positive
six-dimensional Gaussian density, so this comparison is also strict.
The remaining inequalities follow from the positive Gaussian shifts.
\end{proof}

\begin{corollary}[Complete fixed-level power-one criterion]
\label{cor:fixed-level-frontier}
Fix $\alpha\in(0,1)$ and a sequence $\rho_T\in[0,1]$.
Allow any sequence of common physical initial laws $\nu_T$, with
independent uniform initial hidden layers. There exist uniformly
level-$\alpha$ tests whose minimum power over the six partitions tends
to one if and only if
\[
 (T-1)\rho_T^2\to\infty,\qquad
 (T-1)(1-\rho_T)\to\infty.
\]
Thus the power-one boundary is the same at a fixed positive level as
for simultaneous vanishing of both errors. This is a sequence-wise
existence statement, not uniform parameter adaptation.
\end{corollary}
\begin{proof}
The level-$\alpha$ coverage scan in \cref{thm:scan} proves sufficiency.
If $m\rho_T^2$ fails to diverge, choose a subsequence where it is bounded,
then a further subsequence with $\sqrt m\,\rho_T\to a<\infty$.
By \cref{thm:redraw-optimal-power}, the largest possible worst-partition
power converges to $\pi_6(\alpha,a)<1$; for $a=0$ it equals $\alpha$.
Hence no uniformly level-$\alpha$ test can have power tending to one
on the original sequence.
If $m(1-\rho_T)$ fails to diverge, choose a subsequence with this quantity
bounded and then converging to $b<\infty$. The no-switch upper bound gives
\[
 \limsup_T\min_c\E_{c,\rho_T}\phi_T
 \leq1-(1-\alpha)e^{-b/2}<1
\]
on that subsequence. This proves the other necessity.
\end{proof}

\begin{theorem}[Exact finite-trajectory composite risk as a convex-hull problem]
\label{thm:finite-composite-variational}
Assume a uniform common physical initial law for this statement.
On the finite admissible path space $\Omega_T$, write
$\bar P_\rho=6^{-1}\sum_{c\in\mathcal C}P_{c,\rho}^{(T)}$.
Let $\mathcal O$ be the set of isomorphism classes of connected labelled
UU graphs on five nodes. For a representative $G_o$ define the
relabeling-averaged null law
\[
 Q_o=\frac1{120}\sum_{\sigma\in S_5}P_{\sigma G_o}^{(T)}.
\]
For simplex weights $\lambda=(\lambda_o)_{o\in\mathcal O}$, put
$Q_\lambda=\sum_o\lambda_o Q_o$. Then
\begin{align}
 \mathcal R_{T,\mathrm{comp}}(\rho)
 &=\max_{\lambda\in\Delta(\mathcal O)}
       \sum_{x\in\Omega_T}\min\{Q_\lambda(x),\bar P_\rho(x)\}\notag\\
 &=1-\min_{\lambda\in\Delta(\mathcal O)}
                    d_{\mathrm{TV}}(Q_\lambda,\bar P_\rho).
 \label{eq:finite-composite-variational}
\end{align}
Equivalently, the exact risk is the value of the finite linear program
\[
 \begin{split}
 \text{maximize }&\sum_{x\in\Omega_T}u_x,\\
 \text{subject to }&
 0\leq u_x\leq\bar P_\rho(x),\quad
 u_x\leq\sum_o\lambda_o Q_o(x),\\
 &\lambda_o\geq0,\qquad\sum_o\lambda_o=1.
 \end{split}
\]
In particular, the risk equals one if and only if the averaged
alternative law belongs to the convex hull of the null path laws.
\end{theorem}
\begin{proof}
Average any randomized test over $S_5$.
This cannot increase its worst-case null rejection probability.
Because the group is transitive on the six partitions, the averaged test
has a common alternative miss probability equal to the original test's
average miss probability, which is no larger than its maximum.
It therefore suffices to optimize over invariant tests.
For such tests every null graph in an isomorphism class has the same
rejection probability, equal to that under $Q_o$.
The alternative term equals $\E_{\bar P_\rho}(1-\phi)$.
Thus the risk is
\[
 \inf_\phi\max_{\lambda\in\Delta(\mathcal O)}
 \left\{\E_{Q_\lambda}\phi+
                    \E_{\bar P_\rho}(1-\phi)\right\}.
\]
All distributions and tests lie in finite-dimensional compact convex
sets and the objective is bilinear. The finite minimax theorem exchanges
the infimum and maximum. For fixed $\lambda$, minimization over tests
gives the likelihood overlap $\sum_x\min\{Q_\lambda(x),\bar P_\rho(x)\}$.
The two laws are invariant, so an invariant likelihood test attains this
same value, justifying optimization over all tests in this step.
The overlap equals one minus total variation, and introducing $u_x$
gives the displayed linear program.
Finally, if an invariant law belongs to the hull of all labelled null
laws, averaging that representation over $S_5$ places it in the hull of
the $Q_o$, and conversely. Compactness implies that zero minimum total
variation is equivalent to hull membership.
\end{proof}

\begin{corollary}[A finite blind window caused solely by unknown topology]
\label{cor:two-move-composite-blindness}
For $T=1$ or $T=2$, any $\rho\in[0,1]$, and any common physical
initial law $\nu$,
\[
 \mathcal R_{T,\mathrm{comp}}(\rho)=1,\qquad
 \beta_T^*(\alpha,\rho)=\alpha\quad(0\leq\alpha\leq1).
\]
For comparison, at $T=2$ the point-null sum risk is
$1-\rho/4$, and the known-partition pairwise sum risk is $1-\rho/2$.
Thus topology uncertainty eliminates all minimax discrimination at
this trajectory length, not merely at the two persistence endpoints.
\end{corollary}
\begin{proof}
For $T=1$, every benchmark path law equals the $K_5$ null law.
For $T=2$, the likelihood of a fixed partition has the form
$1+\rho(2S_c-1)$. Averaging gives the exact affine identity
\[
 \bar P_\rho^{(2)}
 =(1-\rho)P_{K_5}^{(2)}+\rho\bar P_1^{(2)}.
\]
At $\rho=1$, each fixed-partition law is a uniform mixture of the SRW
laws on its two component cycles. Hence $\bar P_1^{(2)}$ is itself a
mixture of single-layer null laws. The displayed identity places
$\bar P_\rho^{(2)}$ in their convex hull for all $\rho$, without
requiring uniform $\nu$.
For every test, its maximum alternative miss probability is at least
its miss probability under $\bar P_\rho^{(2)}$.
Its worst null size plus this average miss probability is at least one.
A constant test attains sum risk one.
Likewise, any uniformly level-$\alpha$ test has average alternative power
at most $\alpha$, and hence minimum alternative power at most $\alpha$.
The constant randomized test attains $\alpha$.
The point-null comparisons follow from \cref{cor:short-trajectory-risk}
and \eqref{eq:exactrisk}.
\end{proof}

\begin{theorem}[Three moves are the shortest nontrivial composite experiment]
\label{thm:three-move-detection}
Assume a uniform common physical initial law.
For every $0<\rho<1$,
$\mathcal R_{3,\mathrm{comp}}(\rho)<1$ and
$\beta_3^*(\alpha,\rho)>\alpha$ for every $\alpha\in(0,1)$.
Together with \cref{cor:two-move-composite-blindness}, three physical moves
are the shortest trajectory admitting nontrivial minimax discrimination.
More explicitly,
\[
 \mathcal R_{3,\mathrm{comp}}(\rho)\leq
 \begin{cases}
 1-\rho(4-7\rho)/96,&0<\rho\leq1/2,\\
 1-(1-\rho)(701\rho-273)/8352,&1/2<\rho<1.
 \end{cases}
\]
This upper bound is not asserted to be the exact risk.
\end{theorem}
\begin{proof}[Proof with a finite enumeration certificate]
Order the five path shapes as $ABAB$, $ABAC$, $ABCA$, $ABCB$, $ABCD$.
Consider the randomized rejection probabilities
\[
 f_-=(0,1,5/12,0,1/8),\qquad
 f_+=(0,1,107/522,32/87,10/87).
\]
Their worst-case null sizes are respectively $a_-=5/16$ and
$a_+=43/116$. These finite assertions are certified by direct exact
enumeration over every connected ten-bit graph mask, as specified in
\cref{sec:v006-certificate}; no floating-point tolerance is used.
The five alternative shape probabilities, the same for every partition,
are
\[
 \frac1{16}\big((1+\rho)^2,\,
 3+2\rho-\rho^2,\,
 3-2\rho-\rho^2,\,
 3+2\rho-\rho^2,\,
 6-4\rho+2\rho^2\big).
\]
Their dot products with the two tests minus the respective null sizes
are $\rho(4-7\rho)/96$ and
$(1-\rho)(701\rho-273)/8352$.
The first is strictly positive on $(0,1/2]$ and the second on $(1/2,1)$.
Size plus worst-case miss equals one minus this positive gap.

For any desired $\alpha\in(0,1)$, choose the applicable witness $f$,
of size $a$ and power $a+d$ with $d>0$.
If $\alpha<a$, use $(\alpha/a)f$.
If $\alpha\geq a$, use
$\theta+(1-\theta)f$ with $\theta=(\alpha-a)/(1-a)$.
The resulting null size is at most $\alpha$ and power exceeds $\alpha$.
This proves the fixed-level assertion. The two-move lower bound proves
minimality of the trajectory length.
\end{proof}

\begin{remark}[Zero size versus vanishing size]
At $\rho=1$, $\beta_T^*(\alpha,1)=\alpha$ exactly: the no-switch upper
bound is attained by the constant randomized test.
At any finite $T$, however, $\beta_T^*(0,\rho)=0$ for every $\rho$.
Indeed, the $K_5$ null assigns positive probability to every admissible
path from every initial node in the support of $\nu$; all benchmark
alternative paths lie in that support. A nonnegative test of exactly
zero null size must vanish on all such paths.
Thus \cref{thm:frozen-optimal-power} is not asserted at $\alpha=0$.
There is no contradiction with power $1-e^{-b/2}$ at a \emph{vanishing}
positive size: setting size to zero and taking the long-trajectory limit
are different operations.
The additional $\alpha e^{-b/2}$ in the fixed-level optimal power is
obtained by randomizing on otherwise accepted paths, not by extracting
extra layer information from a no-switch trajectory.
\end{remark}

\begin{remark}[Parameter and initialization scope]
All benchmark comparisons use the same physical initial law under the null
and alternative and an independent uniform initial layer. The exact
unknown-partition formula and its six-dimensional local limit additionally
are first proved with a uniform physical initial law for permutation
invariance; \cref{cor:arbitrary-initial-law} removes this restriction on
the risk identity and local limits by conditioning on the observed start.
The freezing limit and \cref{cor:frozen-remainder} also allow arbitrary
common physical initialization. Optimal sum-risk tests may depend on the specified $\rho$;
the observable level-$\alpha$ scan itself does not, but selecting a vanishing
$\alpha_T$ for a consistency statement may use a separation sequence.
No uniform parameter-adaptation claim is made.
The finite remainder is a conservative certificate and can be vacuous;
it is not a prediction of Monte Carlo error or a fitted convergence rate.
\end{remark}

\begin{remark}[What the benchmark establishes]
The regime $\rho=0$ is exactly an SRW on $K_5$ for any trajectory length.
At $\rho=1$, the path law is a mixture of null SRWs on two different
five-cycles, not the SRW on $K_5$. It need not equal any one fixed graph's
path law, yet uniform composite-null testing is still impossible.
Consequently $T\rho^2$ alone is not the full unknown-topology frontier.
This illustrates an obstruction from the convex hull of the null family
that a nearest-single-kernel certificate may fail to capture.
The scan is an observable benchmark procedure, not a solution for arbitrary
$n$, arbitrary topology, or physical layer counting.
\end{remark}

\section{Elementary probability tools and constants}
\label{sec:tools}
For finite laws with $P\ll Q$, the log-sum inequality gives
convexity of KL and its data-processing inequality under a partition.
Taking the partition $\{A,A^c\}$ with $A=\{x:P(x)\geq Q(x)\}$,
$\StrataTV(P,Q)=P(A)-Q(A)$. For fixed $b=Q(A)\in(0,1)$,
the second derivative of binary KL in $a=P(A)$ is
$1/[a(1-a)]\geq4$, whereas its value and first derivative vanish at $a=b$.
Hence $\StrataKL(P\Vert Q)\geq2\StrataTV(P,Q)^2$. Endpoints follow by continuity or
infinite KL. This proves the precise Pinsker convention used above.

If $B\sim\operatorname{Bin}(N,q)$ and $\mu=Nq$, independence and
$\log(1+u)\leq u$ give
\[
 \log\E e^{\lambda(B-\mu)}\leq\mu(e^\lambda-1-\lambda).
\]
For $0\leq\lambda<3$, the series inequality
$k!\geq2\,3^{k-2}$, $k\geq2$, yields
\[
 e^\lambda-1-\lambda\leq\frac{\lambda^2}{2(1-\lambda/3)}.
\]
For $\mu>0$, taking $\lambda=u/(\mu+u/3)$ in the exponential Markov
inequality gives
\[
 \Prob(B-\mu\geq u)\leq
 \exp\left[-\frac{u^2}{2(\mu+u/3)}\right].
\]
The value $u=\sqrt{2\mu x}+2x/3$ satisfies
$u^2\geq2x(\mu+u/3)$, establishing the upper tail used in
\cref{lem:shell}. The exact inversion of this particular Bernstein
bound is $u=x/3+\sqrt{2\mu x+x^2/9}$. We use a safe transparent constant;
we do not assert that sharper binomial-specific constants are false.
The zero-mean case is degenerate. Also
$e^{-\lambda}-1+\lambda\leq\lambda^2/2$ for $\lambda\geq0$, which yields
\[
 \Prob(B\leq\mu-v)\leq e^{-v^2/(2\mu)}.
\]
For $v>\mu$, the event is empty. Standard Bernstein and Hoeffding
forms are also recorded in Stark's notes\footnote{P. B. Stark, \emph{Statistics 240 Lecture Notes}, revised November 4, 2010, Secs.~1.17.5--1.17.7, \url{https://www.stat.berkeley.edu/~stark/Teach/S240/Notes/ch1.pdf}.}.

For independent Bernoulli variables, the centered log MGF has second
derivative equal to a tilted Bernoulli variance, at most $1/4$.
Integrating twice from zero yields a bound $\lambda^2/8$ per variable.
Chernoff optimization for a sum of $m$ such variables gives
$\Prob(S-\E S\geq u)\leq e^{-2u^2/m}$ and the identical lower-tail bound.
Finally, with $A=\sum_x\sqrt{P(x)Q(x)}$, Cauchy--Schwarz gives
\[
 \StrataTV(P,Q)=\frac12\sum_x|\sqrt{P(x)}-\sqrt{Q(x)}|
                                (\sqrt{P(x)}+\sqrt{Q(x)})
 \leq\frac12\sqrt{(2-2A)(2+2A)}=\sqrt{1-A^2}.
\]

\section{Exact three-step composite risk for a known cycle partition}
\label{sec:strata-t002-results}

\subsection{Model and scope}
To complement \cref{thm:three-move-detection} (which treats an unknown cycle
partition on $V=\{1,\ldots,5\}$), we now analyze the exact three-step composite
risk when the cycle partition is fixed and known.
For convenience under affine symmetries, index the physical vertex set by
$\mathbb Z_5=\{0,1,2,3,4\}$ with the fixed partition
\[
 C_0=(0,1,2,3,4,0),\qquad C_1=(0,2,4,1,3,0).
\]
These cycles partition the edges of $K_5$ into colors $0,1$; write
$c(i,j)$ for the color of an unordered edge.
The null class $\mathcal G_5$ contains all 728 connected labelled
undirected, unweighted simple graphs. Its path laws $Q_G$ are simple
random walks with a \emph{uniform physical initial vertex}, not
graph-dependent stationary initialization.
The alternative $P_\rho$ starts with a uniform physical vertex and an
independent uniform hidden layer. Each transition first stays in the
layer with probability $(1+\rho)/2$, or switches otherwise, and then
chooses either cycle neighbor uniformly. Here $\rho\in[0,1]$ and
$T=3$ means three transitions and four physical observations $(i,j,k,l)$.
The cycle subscripts above are local color labels.

For randomized rejection rules $0\le\phi\le1$, the benchmark risk is
\begin{equation}
 R_3(\rho)=\inf_\phi\left\{\max_{G\in\mathcal G_5}
 \mathbb E_{Q_G}[\phi]+\mathbb E_{P_\rho}[1-\phi]\right\}.
 \label{eq:strata-t002-risk}
\end{equation}
The partition and $\rho$ are fixed.
This is an error sum, not accuracy or a fixed-significance power curve.
The benchmark does not calibrate an unknown-partition scan or identify
a physical layer count.

\subsection{Test and local degree formula}
Put $c_0=c(i,j)$, $c_1=c(j,k)$, $c_2=c(k,l)$ and $\eta=109/111$.
The certified physical-path test is
\begin{equation}
 \phi(i,j,k,l)=\begin{cases}
 \mathbf1\{c_2\ne c_0\},&k=i,\\
 1-(1-\eta)\mathbf1\{l=j\},&k\ne i,\ c_0=c_1,\\
 \mathbf1\{c_2=c_1,\ l\ne j\},&c_0\ne c_1.
 \end{cases}
 \label{eq:strata-t002-test}
\end{equation}
Consecutive equal vertices have zero probability under both models and
can be assigned test value zero. Hidden-layer labels are not observed.

Let $N_G(i)$ be the neighbors, $d_i$ the degree, and $d_i^c\le2$
the degree in color $c$ (superscripts denote colors, not powers).
Averaging the last step conditional on $i\to j\to k$ gives
\begin{equation}
 g_G(i,j,k)=\begin{cases}
 d_i^{\,1-c_0}/d_i,&k=i,\\
 1-\dfrac{2}{111d_k},&k\ne i,\ c_0=c_1,\\
 (d_k^{\,c_1}-1)/d_k,&c_0\ne c_1.
 \end{cases}
 \label{eq:strata-t002-local-g}
\end{equation}
Therefore
\begin{equation}
 \mathbb E_{Q_G}[\phi]=\frac15\sum_{i=0}^4
 \sum_{j\in N_G(i)}\sum_{k\in N_G(j)}
 \frac{g_G(i,j,k)}{d_i d_j}.
 \label{eq:strata-t002-local-mean}
\end{equation}
The cases respectively count color-changing backtracks, the sole
return-to-$j$ choice with loss $2/111$, and same-color last edges
excluding that return. No stationary path-reversal assumption is used.
Direct exact rational calculation confirms that this identity matches summation
over all 320 paths for all 728 null graphs (\cref{tab:strata-t002-edge-max}).
The worst expectation is
\begin{equation}
 a=\max_G\mathbb E_{Q_G}[\phi]=443/888.
 \label{eq:strata-t002-alpha}
\end{equation}
It is attained precisely by $K_5$ and the ten graphs in $\mathcal H$,
which delete three consecutive edges of either cycle from $K_5$.
Each has seven edges and degree multiset $\{2,2,3,3,4\}$.

\begin{table}[tbp]
\caption{Exact null expectations by edge count from the three-step rational
certificate for the fixed test and partition.}
\label{tab:strata-t002-edge-max}
\centering
\begin{tabular}{@{}ccc@{}}
\toprule
Edges & Connected labelled graphs & Maximum $\mathbb E_{Q_G}[\phi]$\\
\midrule
4 &125&$439/1110$\\
5 &222&$55/111$\\
6 &205&$4819/9990$\\
7 &120&$443/888$\\
8 &45&$13193/26640$\\
9 &10&$7795/15984$\\
10&1&$443/888$\\
\bottomrule
\end{tabular}
\end{table}

Uniform averaging over starting vertices is essential: the recorded
maximum conditional rejection probability at one starting vertex is
$1879/2664>a$. A pointwise vertex bound cannot replace the average.

\subsection{Affine reduction}
The 20 maps $z\mapsto az+b$ on $\mathbb Z_5$ preserve or globally
exchange the colors and preserve the test expectation.
Burnside's count gives
\[
 (728+4\cdot3+5\cdot40+10\cdot4)/20=49
\]
orbits of connected null graphs.
Arbitrary $S_5$ relabellings need not preserve the fixed partition.

\begin{table}[tbp]
\caption{Fixed connected graphs under affine group elements.}
\label{tab:strata-t002-burnside}
\centering
\begin{tabular}{@{}lcc@{}}
\toprule
Element type & Number & Fixed graphs per element\\
\midrule
Identity&1&728\\
Nonzero translation (order 5)&4&3\\
Reflection (order 2)&5&40\\
Order 4&10&4\\
\bottomrule
\end{tabular}
\end{table}

\Cref{tab:strata-t002-burnside} summarizes the counts.
The identity count follows from $c_1=1$ and
\[
c_n=2^{\binom n2}-\sum_{k=1}^{n-1}
 \binom{n-1}{k-1}c_k2^{\binom{n-k}{2}},
 \quad(c_1,\ldots,c_5)=(1,1,4,38,728).
\]
A translation has the two cycles as edge orbits and three connected
unions. A reflection fixes a center and exchanges two vertex pairs:
both spoke pairs selected give 16 connected graphs; exactly one selected
requires at least one cross-pair matching and gives $2\cdot3\cdot4=24$;
neither selected isolates the center. An order-four element fixes a
center and cycles four vertices, with edge-orbit sizes $4,4,2$;
connectivity requires the spokes, leaving two free bits and four graphs.
\Cref{app:strata-t002-certificate} lists all 49 representatives.
The orbit count has an elementary proof, but the worst-null bound still
uses finite rational classification: this is a computer-assisted finite
certificate, not a classification-free bound for general networks.

\subsection{Extended exact risk interval}
Let $\overline Q_{\mathcal H}$ be the uniform mixture of the ten
$\mathcal H$ path laws and define
\begin{equation}
 Q_\rho^\star=(1-t)Q_{K_5}+t\overline Q_{\mathcal H},
 \qquad t=\frac{45}{37}\rho(2+\rho).
 \label{eq:strata-t002-mixture}
\end{equation}
Every component has null expectation $a$.
All pathwise likelihood-sign conditions hold on $[1/18,12/31]$:
$P_\rho-Q_\rho^\star\ge0$ where $\phi=1$, $\le0$ where $\phi=0$,
and $=0$ where $\phi=\eta$.
Mixture validity additionally requires $0\le t\le1$.
Its upper endpoint is $\beta=\sqrt{82/45}-1$, and
\[
 t(1/3)=35/37<1<t(12/31)=1080/961.
\]
Monotonicity of $t$ shows $1/3<\beta<12/31$ without numerical root
approximation. The common interval is $[1/18,\beta]$, including $\beta$,
where $Q_\beta^\star=\overline Q_{\mathcal H}$.

The alternative expectation of the fixed test is
\[
 \mathbb E_{P_\rho}[\phi]=443/888+(55/222)\rho-(223/888)\rho^2.
\]
The null bound supplies a risk upper bound.
Conversely, the worst null exceeds any null-mixture expectation, and
the sign conditions make $\phi$ optimal for $(Q_\rho^\star,P_\rho)$.
Thus
\[
 R_3(\rho)\ge\sum_x\min\{Q_\rho^\star(x),P_\rho(x)\}
 =1+a-\mathbb E_{P_\rho}[\phi],
\]
matching that upper bound. The certified result is
\begin{equation}
 \boxed{R_3(\rho)=1-\frac{\rho(220-223\rho)}{888},
 \quad\frac1{18}\le\rho\le\sqrt{\frac{82}{45}}-1.}
 \label{eq:strata-t002-exact-risk}
\end{equation}
This is an interval certificate, not only discrete grid agreement.
Outside the certified interval, the same test gives
$R_3(\rho)\le1-\rho(220-223\rho)/888$, not certified equality.
The bound is strictly below one for $0<\rho<220/223$.
For direct comparison with the unknown-partition problem in
\cref{tab:v006-risks}, \eqref{eq:strata-t002-exact-risk} yields
$R_3(0.10)=28941/29600\approx0.977736$ and
$R_3(0.25)=4517/4736\approx0.953758$, versus the unknown-partition risks
$0.996563$ and $0.993635$, quantifying the three-move composite-null cost
of partition uncertainty.
Neither $\beta$ nor $220/223$ is established as a physical
detectability phase transition.

\subsection{Obstruction to a low-correlation boundary relaxation}
A natural way to attempt extending the exact risk interval below $\rho=1/18$
is to modify $\phi$ from zero to $1/3$ on the 40 paths
$F=\{(i,j,k,j):c(i,j)\ne c(j,k)\}$, and from $\eta$ to one on the 20 paths
$M=\{(i,j,k,j):i\ne k,\ c(i,j)=c(j,k)\}$, aiming for a composite null level
of $13/24$. However, the connected nonregular null graph
\[
G_J=K_5\setminus\{\{2,3\},\{3,4\}\},
\quad(d_0,d_1,d_2,d_3,d_4)=(4,4,3,2,3)
\]
has $\mathbb E_{Q_{G_J}}[\phi]=13193/26640$,
$Q_{G_J}(F)=49/360$, and $Q_{G_J}(M)=61/720$.
Under the modified test $\widetilde\phi$,
\begin{align}
 \mathbb E_{Q_{G_J}}[\widetilde\phi]
 &=\frac{13193}{26640}+\frac13\frac{49}{360}
   +\frac2{111}\frac{61}{720}\notag\\
 &=\frac{1171}{2160}=\frac{13}{24}+\frac1{2160}>\frac{13}{24}.
 \label{eq:strata-t002-counterexample}
\end{align}
Thus the $13/24$ null level fails by an exact rational excess of $1/2160$.
For a smaller perturbation $\phi_F=y$, $\phi_M=\eta+(2/37)y$, the
$K_5/\mathcal H$ slope is $19/148$, whereas $G_J$ has slope $937/6660$;
keeping $G_J$ below the envelope requires $y\le97/328<1/3$.
Hence nonregular subgraphs prevent extending the interval via this simple
relaxation, leaving the exact risk curve for $\rho\in(0,1/18)$ and
$\rho\in(\beta,1)$ open.

\subsection{Exact-arithmetic implementation note}
All rational identities, null-graph enumerations, and path-sign checks in
this section were carried out in exact rational arithmetic using Python 3.12.10
standard-library fractions, eliminating floating-point rounding error.

\FloatBarrier
\section{Trajectory-based numerical validation}
\label{sec:experiments}
\subsection{Numerical checks of the unknown-partition local limit}
\label{sec:v003-local-validation}

To check the fixed-$K_5$ point-null theory in
\cref{thm:unknown-partition-minimax,cor:local-partition-cost}, we generated
$20\,000$ independent null trajectories for each $T\in\{64,256,1024,4096\}$
with uniform initial nodes and evaluated $\min\{1,\bar\Lambda_\rho\}$ at
$\rho=a/\sqrt{T-1}$, for $a\in\{0.5,1,2,3\}$.
Its sample mean is an unbiased estimate of the exact minimax sum risk,
by \eqref{eq:unknown-partition-risk}. A separate sample of $200\,000$
Gaussian vectors using the common-factor representation estimated
$\mathcal L_6(a)$. The seed was $20261009$, with independent substreams
for different $T$ and for the Gaussian calculation; different values of
$a$ at the same $T$ shared trajectories.

Enumeration of all $80$ admissible two-move paths verified the score
covariance matrix with diagonal $1$ and off-diagonal $1/5$.
Complete path enumeration for $T=2,3$ at
$\rho\in\{0,0.1,0.5,0.9,1\}$ agreed with
\cref{cor:short-trajectory-risk} to floating-point precision.
The normalized finite-path scores have the stated population covariance
for every $m$, because distinct martingale increments are uncorrelated.
At $T=4096$, the empirical diagonal entries ranged from $0.991395$ to
$1.010722$, and the off-diagonal entries from $0.185282$ to $0.209258$;
the largest absolute entrywise error was $0.014718$.

\begin{table}[htbp]
\centering
\caption{Point-null sum-risk estimates at $T=4096$.
Parentheses give one Monte Carlo standard error. The oracle column is
the analytic known-partition local limit, not a fitted estimate.}
\label{tab:v003-local-risk}
\begin{tabular}{@{}cccc@{}}
\toprule
$a$ & Finite-path risk & $\mathcal L_6(a)$ estimate & $2\Phi(-a/2)$\\
\midrule
$0.5$ & $0.884394\ (0.001019)$ & $0.882848\ (0.000324)$ & $0.802587$\\
$1$ & $0.760718\ (0.001770)$ & $0.758287\ (0.000563)$ & $0.617075$\\
$2$ & $0.490925\ (0.002544)$ & $0.487638\ (0.000803)$ & $0.317311$\\
$3$ & $0.248643\ (0.002362)$ & $0.246387\ (0.000745)$ & $0.133614$\\
\bottomrule
\end{tabular}
\end{table}

\begin{figure}[t]
\centering
\includegraphics[width=\linewidth]{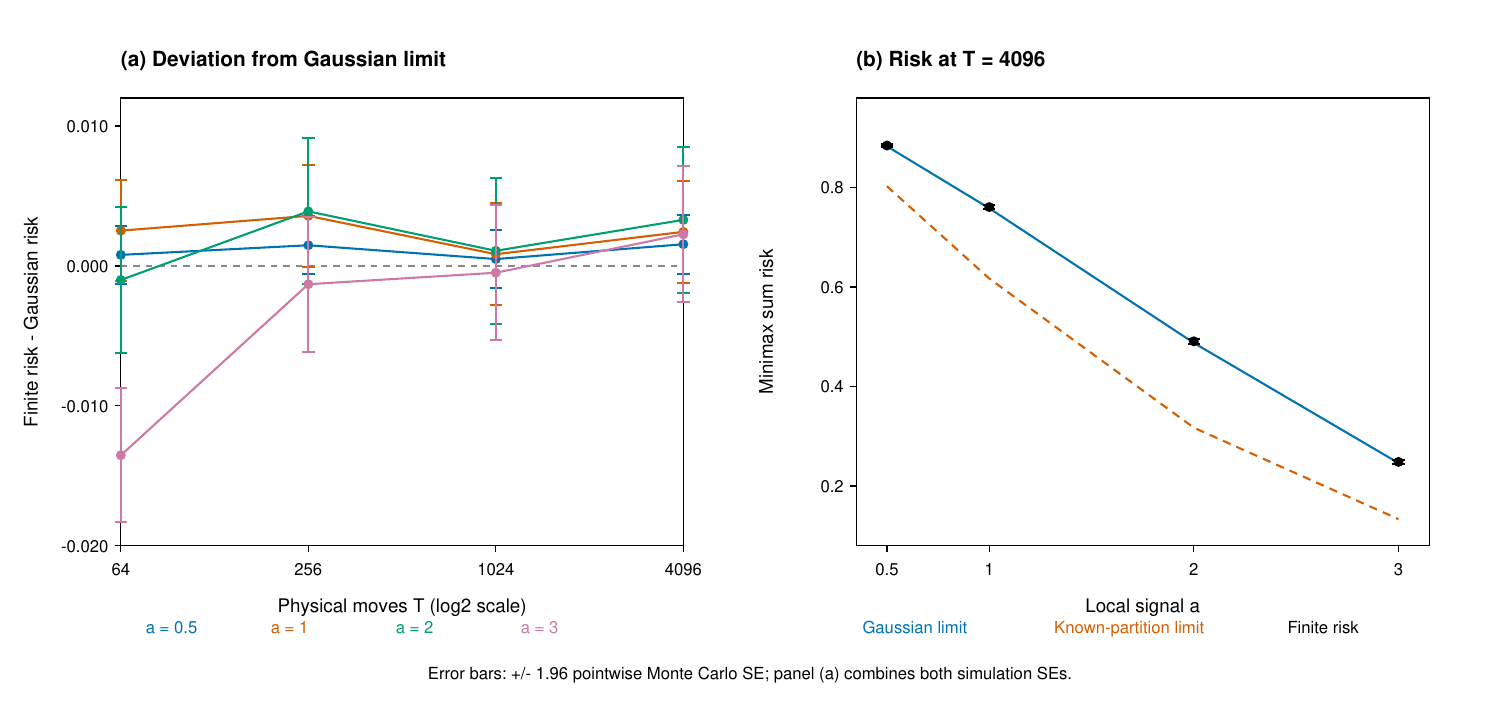}
\caption{Validation of the point-null local limit.
(a) Finite-path risk minus the estimated Gaussian limit.
Error bars use $1.96$ times the combined standard error of the independent
finite-path and Gaussian means.
(b) Finite-path risk at $T=4096$ compared with the Gaussian and
known-partition limits, with $1.96$ finite-path standard-error bars.
Lines join the four sampled signal values as visual guides.
Error bars are pointwise, not simultaneous.}
\label{fig:v003-local-limit}
\end{figure}

Fifteen of the sixteen finite-path estimates (\cref{tab:v003-local-risk,fig:v003-local-limit})
differed from the Gaussian estimate by less than two combined standard errors.
The exception, $T=64,a=3$, had risk $0.232857$ versus $0.246387$,
a difference of $-0.013531$ or $-5.55$ combined standard errors.
This visible short-path discrepancy is consistent with a finite-$T$
correction and cautions against treating every sampled point as asymptotic.
All sampled points at $T=1024$ and $T=4096$ were within two combined
standard errors. These descriptive comparisons support the local limit
and the partition-uncertainty cost; they do not establish a convergence
rate or validate the unknown-topology composite-null scan.

\subsection{Composite-null scan validation}
\label{sec:v004-composite-validation}
To evaluate the coverage-gated scan in \eqref{eq:scantest}, we simulated
$10\,000$ independent trajectories per configuration for
$T\in\{256,1024,4096\}$,
$\rho\in\{0,0.02,0.05,0.1,0.25,0.5,0.9,0.99,1\}$, and
$\alpha\in\{0.05,0.01\}$. Physical initial nodes and initial hidden layers
were independent and uniform; simulation used switch-then-move dynamics.
One partition suffices by permutation symmetry of the scan.
Independent random substreams (seed $20261010$) were used for different
configurations; the two significance levels shared trajectories.

Among the $728$ connected labelled UU graphs on five nodes, every one of
the $727$ proper subgraphs of $K_5$ fails the complete-edge gate
identically. We enumerated these graphs, rather than simulating all of
them. The only null requiring a numerical rejection-rate check is $K_5$.
Independent $K_5$ controls gave rejection rates
$0.0039,0.0066,0.0064$ at level $0.05$, and
$0.0003,0.0017,0.0013$ at level $0.01$, in increasing order of $T$.
Their pointwise Wilson $95\%$ upper limits were below the nominal levels.
Single-cycle null controls gave zero gated rejections, whereas the ungated
scan rejected every sampled path at both levels and all three lengths.
This contrast demonstrates why the coverage gate is essential for
composite-null validity.

\begin{table}[t]
\centering
\caption{Coverage-gated scan rejection rates at $\alpha=0.05$.
Each entry uses $10\,000$ independent trajectories.
At $\rho=0$ the benchmark equals the null, so entries are false-positive
rates; entries of one reflect zero observed misses, not a proof of
zero population miss probability.}
\label{tab:v004-power}
\begin{tabular}{@{}cccc@{}}
\toprule
$\rho$ & $T=256$ & $T=1024$ & $T=4096$\\
\midrule
$0$ & $0.0042$ & $0.0058$ & $0.0057$\\
$0.05$ & $0.0162$ & $0.0812$ & $0.5542$\\
$0.1$ & $0.0707$ & $0.5638$ & $0.9998$\\
$0.25$ & $0.8221$ & $1.0000$ & $1.0000$\\
$0.5$ & $1.0000$ & $1.0000$ & $1.0000$\\
$0.99$ & $0.6495$ & $0.9907$ & $1.0000$\\
$1$ & $0$ & $0$ & $0$\\
\bottomrule
\end{tabular}
\end{table}

\begin{figure}[t]
\centering
\includegraphics[width=\linewidth]{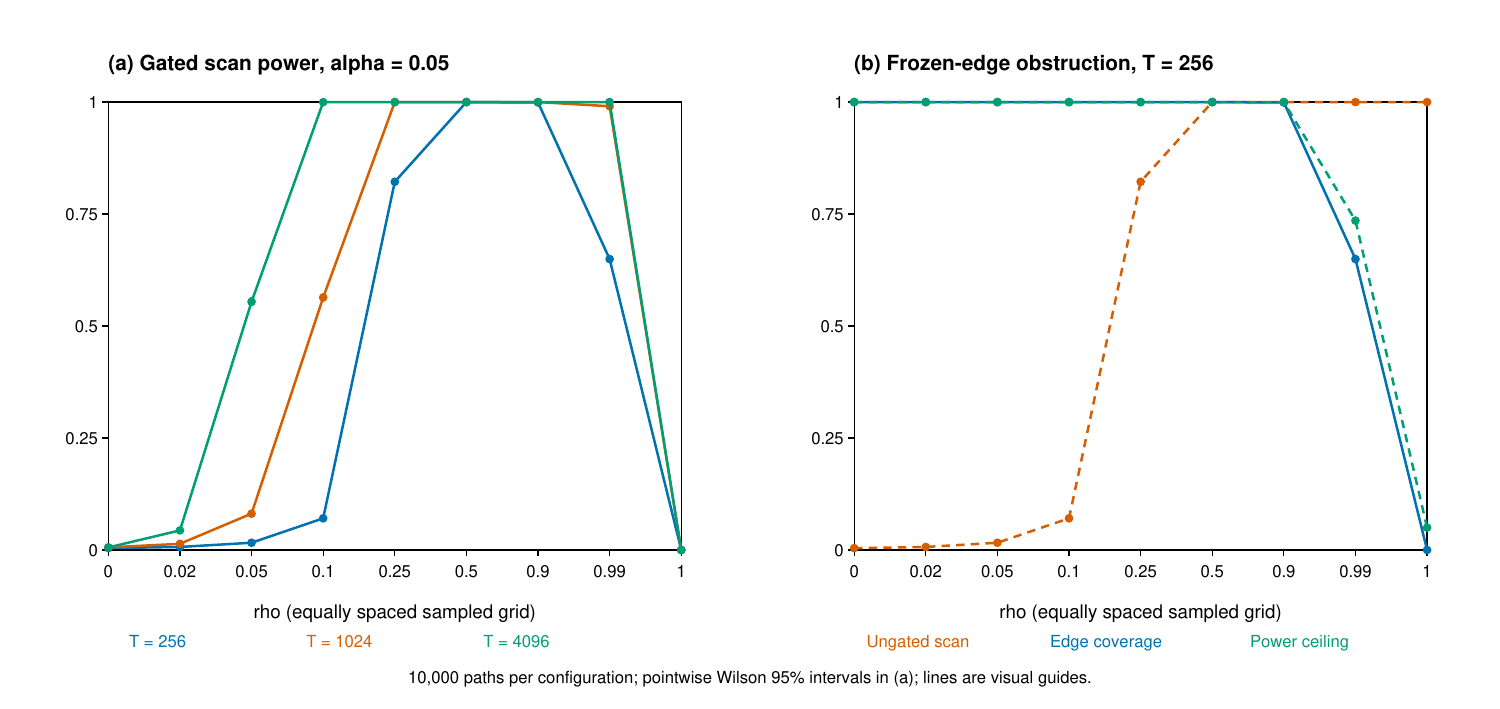}
\caption{Composite-null scan validation.
(a) Gated rejection rates with pointwise Wilson $95\%$ intervals.
(b) Ungated rejection, complete-edge coverage, and the no-switch power
ceiling $1-(1-\alpha)((1+\rho)/2)^{T-1}$ at $T=256,\alpha=0.05$.
The horizontal positions are equally spaced grid indices, not a linear
scale for $\rho$; lines are visual guides between sampled values.}
\label{fig:v004-composite-scan}
\end{figure}

Power (\cref{tab:v004-power,fig:v004-composite-scan}) is high in an interior
regime but low near independent redraw and exact freezing. At $T=256,\rho=0.99$, the ungated scan always rejected,
but complete-edge coverage and gated power were both $0.6495$, below
the theoretical power ceiling $0.7354$.
At $T=1024$ the power at that parameter rose to $0.9907$.
At $\rho=1$, the gated scan never rejects: a path remains on a single
cycle and cannot cover all ten edges. This is consistent with the
convex-hull obstruction; a general level-$\alpha$ test has power at most
$\alpha$, not necessarily zero.

The coverage bound is numerically conservative: most sampled miss bounds
in \eqref{eq:scanpower} clip at one. For $T=4096,\rho=0.1,\alpha=0.05$,
the bound is approximately $0.2775$, compared with empirical miss rate
$0.0002$. The experiment supports the mechanism of the consistency
frontier, but neither estimates its asymptotic rate along shrinking
parameter sequences nor establishes sharp finite-sample constants.

\subsection{Shrinking-parameter sequences and the sharp frozen limit}
\label{sec:v005-boundary-scaling}
Next, we follow parameter sequences rather than a fixed persistence grid,
using $20\,000$ independent trajectories per configuration at
$T\in\{256,1024,4096,16384\}$. It tests
$\rho=a/\sqrt m$ with $a=1,3$, $\rho=m^{-1/4}$,
$\rho=1-b/m$ with $b=0.5,2,4$, and $\rho=1-m^{-1/2}$,
where $m=T-1$. Independent substreams used seed $20261011$.
The scan was evaluated at both $\alpha=0.05$ and
$\alpha_T=\min\{0.05,e^{-m^{1/4}}\}$, sharing paths between levels.
For the two growing-separation sequences,
$\log(6/\alpha_T)=o(m\rho_T^2)$ and $m(1-\rho_T)\to\infty$.
For the frozen-window sequences, the slower decreasing level still
satisfies the proof of \cref{thm:sharp-frozen-limit}, because its
scan threshold is $m/2+o(m)$.

\begin{table}[t]
\centering
\caption{Near-freezing power and miss rates at $T=16384$ and decreasing level.
Intervals are pointwise Wilson $95\%$ intervals for power.
The theoretical column is the limiting minimax sum risk; the empirical
column is the miss rate of the achievable gated scan, not a direct
numerical optimization over all tests.}
\label{tab:v005-frozen-limit}
\begin{tabular}{@{}ccccc@{}}
\toprule
$b$ & Power & Miss rate & $e^{-b/2}$ & Power interval\\
\midrule
$0.5$ & $0.22215$ & $0.77785$ & $0.778801$ & $[0.216442,0.227964]$\\
$2$ & $0.63125$ & $0.36875$ & $0.367879$ & $[0.624539,0.637911]$\\
$4$ & $0.86160$ & $0.13840$ & $0.135335$ & $[0.856745,0.866316]$\\
\bottomrule
\end{tabular}
\end{table}

At the largest $T$ (\cref{tab:v005-frozen-limit}), all three limiting powers
$1-e^{-b/2}$ lie inside the corresponding empirical intervals.
The joint probability of at least one switch and incomplete edge coverage
decreased from $0.02375$ to $0.00020$ for $b=0.5$,
from $0.06550$ to $0.00100$ for $b=2$, and
from $0.06695$ to $0.00085$ for $b=4$, between the shortest and longest
paths. At all sampled frozen-window points, power equalled complete-edge
coverage. This supports the mechanism of the proof: the remaining misses
are dominated by no-switch paths once post-switch exploration failure
becomes small. Hidden switch counts are used only for simulation
diagnostics, not by the observable test.

At decreasing level, power for $\rho=m^{-1/4}$ was
$0.73760,0.96620,0.99990,1.00000$, and for $\rho=1-m^{-1/2}$ it was
$0.99485,1.00000,1.00000,1.00000$, in increasing order of $T$.
With fixed $a=1$ or $3$ and fixed level $0.05$, power remained
approximately $0.024$--$0.028$ or $0.450$--$0.485$, respectively.
At decreasing level, power for $a=3$ fell from $0.34925$ to $0.01580$.
These observations are consistent with the consistency frontier,
but the shrinking-level power curve concerns this particular scan.

The decreasing-level $K_5$ control rejection rates were
$0.00175,0.00030,0,0$; the cycle controls never rejected.
At the largest $T$, $\alpha_T\approx1.22\times10^{-5}$ is below what
$20\,000$ samples can accurately validate: a zero-event Wilson upper
limit is approximately $1.92\times10^{-4}$.
Thus the small nominal level is justified by the uniform-level proof,
not by zero observed false positives. Likewise, zero observed misses do
not establish zero population miss probability.

\subsection{Certified finite-trajectory composite risks}
\label{sec:v006-results}
To certify exact finite-trajectory composite risks, we enumerated all
connected UU graphs on five nodes and compressed the resulting null laws into
21 graph isomorphism classes. We evaluated exact rational path probabilities
for $T=3,4,5,6$ and
$\rho\in\{0,.01,.05,.1,.25,.5,.75,.9,.95,.99,1\}$.
Numerical linear programs located candidate least-favorable mixtures
and tests; these were then converted into feasible rational objects.
Recomputed primal overlap and test risk provide rigorous lower and upper
bounds (\cref{tab:v006-risks}). All 44 rational certificates (across the
four path lengths and eleven grid values) passed a separate
exact-rational feasibility and risk check using the stored probability
matrices. This check verifies the rational certificates independently
of the floating-point LP solution; it does not independently regenerate
the four- to six-move probability matrices or rerun the optimization.
For all 11 tested values at $T=3$, the rational bounds coincide exactly.
At $T=4,5,6$ they coincide at the endpoints; the maximum remaining gap
is $1.184\times10^{-13}$. Printed decimals in \cref{tab:v006-risks} are rounded,
not exact symbolic formulas.

\begin{table}[htbp]
\caption{Exact finite-trajectory composite sum risks under uniform initialization.
The $T=3$ entries have equal rational lower and upper certificates.
Other entries are rounded certified intervals whose widths are at most
$1.184\times10^{-13}$ across the full grid.}
\label{tab:v006-risks}
\centering
\begin{tabular}{@{}ccccc@{}}
\toprule
$\rho$ & $T=3$ & $T=4$ & $T=5$ & $T=6$\\
\midrule
$0.10$ & .996563 & .987354 & .979170 & .971149\\
$0.25$ & .993635 & .972517 & .951177 & .931487\\
$0.50$ & .991474 & .959495 & .918941 & .878018\\
$0.75$ & .992115 & .965158 & .924370 & .872214\\
$0.90$ & .995715 & .981965 & .958321 & .924894\\
\bottomrule
\end{tabular}
\end{table}

The certificates led to \cref{thm:three-move-detection}, which proves
strict separation over the entire open persistence interval, not only
the grid. Separation after three moves is nevertheless weak: even at
$\rho=.5$ the exact sum risk is approximately $.99147$.
Neither this result nor the numerical grid establishes a practical
sample-size guarantee at a prescribed small error rate.
Some least-favorable mixtures in the three-move certificates contain
nonregular null graphs; restricting the unknown null to $K_5$ and five-cycles
would therefore omit relevant certified mixture components.

\subsection{Finite certificate for the three-move witnesses}
\label{sec:v006-certificate}
Encode graph edges in lexicographic order
$01,02,03,04,12,13,14,23,24,34$ by a ten-bit mask.
For each of the 728 connected masks, compute the five path-shape masses
by summing
\[
 \frac{1}{5d_vd_wd_x}
 \quad\text{over all }v\sim w\sim x\sim y
\]
into the corresponding equality pattern of $(v,w,x,y)$.
Their dot products with $f_-$ and $f_+$ in
\cref{thm:three-move-detection} have exact maxima $5/16$ and $43/116$.
The maxima are attained (for example at masks 1023 and 15 respectively),
so they are sizes, not just upper estimates.
For these three-move witnesses, the verification script directly generates
the shape masses for all labelled masks, without using the LP's
graph-isomorphism reduction or its stored shape probabilities.
This directly certifies the two stated null sizes.
The 44 finite-risk certificates in \cref{sec:v006-results} are checked
separately against their stored probability matrices.
The known-partition certificate in \cref{app:strata-t002-certificate}
is a different calculation: it fixes the cycle partition and uses
affine, rather than full permutation, symmetry.

\subsection{Fixed-level power at the two boundary windows}
\label{sec:v007-results}
Finally, we evaluate the fixed-level power limits of
\cref{thm:redraw-optimal-power,thm:frozen-optimal-power}
at $\alpha=.05,.10$, using $T=256,1024,4096$.
Ten independent batches were used per trajectory length.
Each batch contained 10,000 independent $K_5$ calibration trajectories,
5,000 independent null evaluation trajectories, and 5,000 alternative
trajectories per signal value.
Mixture-test calibration used upper ranks with independent continuous
tie breaking and boundary randomization. Exchangeability gives the
nominal level marginally over calibration and test randomness, not
conditionally on one realized calibration sample.
Full-edge gating makes rejection impossible on every proper null graph.
Oracle and backtrack thresholds instead used exact randomized binomial tails.
Standard errors below are computed across the ten independent batch means,
including calibration variability, not by pooling correlated rejections.
The finite-length tests are not claimed
to solve the full finite-sample composite-null optimization problem.

\begin{table}[t]
\caption{Near-redraw powers at $\alpha=.05$ and $T=4096$.
Finite tests are coverage-gated. Parenthesized errors are batch standard
errors for the full-test estimate and the direct Gaussian estimate.
The Gaussian reference uses independent calibration and evaluation samples,
100,000 each per batch, rather than an exact numerical integral.}
\label{tab:v007-redraw}
\centering
\begin{tabular}{@{}ccccc@{}}
\toprule
$a$ & Backtrack & Full trajectory & Known partition & Gaussian full\\
\midrule
$1$ & .14556 & $.15204\;(.00211)$ & .25976 & $.15369\;(.00055)$\\
$2$ & .31046 & $.41226\;(.00395)$ & .63926 & $.41661\;(.00105)$\\
$3$ & .52878 & $.76044\;(.00186)$ & .91394 & $.76361\;(.00072)$\\
\bottomrule
\end{tabular}
\end{table}

At $\alpha=.05$, observed full-test null rejection rates across the
finite redraw grid range from $.04796$ to $.05112$.
At $T=4096$, paired full-minus-backtrack power differences are
$.00648,.10180,.23166$ for $a=1,2,3$; their batch standard errors are
$.00171,.00263,.00238$. These are pointwise descriptive comparisons,
not simultaneous confidence statements over the parameter grid.
Gaussian likelihood-weighted null estimates were also saved as a cross-check.
At $a=3$ their difference from direct alternative simulation has standard
error about $.02164$, so the direct estimates in
\cref{tab:v007-redraw} are the primary reference.

\begin{table}[t]
\caption{Near-freezing randomized-scan powers at $\alpha=.05$, $T=4096$,
and $\rho=1-b/(T-1)$. Errors are batch standard errors.
At $b=0$ the trajectory is frozen; power near $\alpha$ reflects
randomized rejection, not detection of switching.}
\label{tab:v007-freezing}
\centering
\begin{tabular}{@{}ccc@{}}
\toprule
$b$ & Observed power (SE) & Limit $1-.95e^{-b/2}$\\
\midrule
$0$ & $.04844\;(.00078)$ & .05000\\
$.5$ & $.25782\;(.00229)$ & .26014\\
$2$ & $.64714\;(.00223)$ & .65051\\
$4$ & $.86694\;(.00155)$ & .87143\\
\bottomrule
\end{tabular}
\end{table}

For $b=4$ (\cref{tab:v007-freezing}), power increases from $.81182$ at $T=256$
to $.85858$ at $T=1024$ and $.86694$ at $T=4096$.
The final discrepancy from the limiting power is about $-.00449$,
roughly $2.9$ batch standard errors; finite-length bias remains visible.
This does not contradict the asymptotic theorem and is not reported as
exact finite-sample agreement.
The scan uses $\epsilon_m=e^{-\sqrt m}$ and randomized baseline
$(\alpha-\epsilon_m)/(1-\epsilon_m)$.
Its very small nominal scan size is justified by the analytic bound,
not by the finite number of null simulations.

\FloatBarrier
\section{Discussion and limitations}
\label{sec:discussion}

The central distinction is between detecting memory and identifying physical
layers. A non-Markovian projected trajectory is compatible with hidden layers,
but also with temporal networks, nonstationarity, observation noise, or a
higher-order single-layer process. Conversely, a multiplex can project to an
exactly Markovian SRW and be statistically indistinguishable from a single
layer. Independent layer redraw can also produce a Markov kernel that violates
the UU-SRW equiprobable-neighbor constraint. Absence of memory therefore does
not imply compatibility with the null.

The double-five-cycle benchmark separates two obstructions. Near independent
redraw, the path KL to $K_5$ is of order $T\rho^2$. Near a frozen layer, the
path law retains a nonvanishing mixture component of single-layer cycle laws
unless $T(1-\rho)$ diverges. This second obstruction concerns the convex hull
of the composite null, not equivalence to a single fixed kernel. The benchmark
frontier does not automatically extend to arbitrary multilayer topologies.

Two structural idealizations in the $K_5$ benchmark govern how general
multiplex networks behave. First, edge disjointness makes every traversed edge
informative about the active layer up to partition relabelling; when layers
share edges, overlapping transitions reduce edge-level layer identifiability
and contract the divergence to the null. Second, $2$-regularity ensures equal
transition weights across neighbors; when node degrees differ across layers,
projected kernels can violate the equiprobable-neighbor condition of
\cref{prop:equivalence} even under independent redraw ($\rho=0$), making
degree-heterogeneous multiplexes potentially distinguishable without
trajectory memory.

The finite-trajectory result measures a different notion from consistency.
Two moves give no minimax discrimination at all. Under a uniform common
physical initial law, three moves suffice for strict separation at every
$0<\rho<1$, by \cref{thm:three-move-detection}, but the improvement can be
very small: at $\rho=.5$ the exact three-move sum risk is about $.99147$.
This does not imply reliable inference from a four-node observation sequence.
The three-move proof includes a computer-assisted exact enumeration
certificate, whereas the asymptotic benchmark limits have analytic proofs.
The requirement of uniform physical initialization for this finite
certificate is not removed by \cref{cor:arbitrary-initial-law}, which
concerns the point-null risk and its redraw transfer.
For reliable detection, \cref{cor:fixed-level-frontier} shows that both
consistency scales remain necessary and sufficient even when size is held
at a fixed positive level rather than required to vanish.

Fixed-level optimal power and minimal sum risk also answer different
questions. Near freezing, the level-$\alpha$ power frontier is
$1-(1-\alpha)e^{-b/2}$; randomization spends the permitted false-positive
budget on trajectories that do not certify switching.
Near redraw, the full-trajectory Gaussian mixture test has strictly
greater local power than the backtrack-only test, but less than an oracle
given the true cycle partition. This local optimum permits tuning to a
specified persistence parameter and is not an adaptive guarantee.

The geometric result has a similarly limited interpretation. It gives a
high-probability upper certificate for separation, hence a lower bound on
testing error or an upper bound on power. It does not give a matching
geometric detection threshold. Community alignment can serve as an empirical
proxy for angular alignment \cite{Faqeeh2018}, but it is not equivalent to
equality of latent geometries. Infomap frustration is useful as an
interpretable statistic only after null calibration \cite{Rosvall2014,Edler2017};
it is not a proof of multiplexity.

The main limitations are:
\begin{enumerate}
  \item one dependent trajectory may explore the graph nonuniformly;
  \item the geometric theorem concerns two hard-threshold circular layers
  with a common radius and bounded angular perturbations; equal degrees are
  not required, but explicit minimum-degree and connectivity conditions are;
  \item fixed node attributes add information only through an explicit
  generative relation to layer-dependent edges;
  \item the physical number of layers is generally nonidentifiable;
  \item general fitted-graph calibration and numerical phase diagrams remain
  unvalidated; unseen edges, mixing time, and rare-edge visitation matter;
  \item finite-instance checks cannot establish proof correctness or novelty.
\end{enumerate}

The practical aim is a scoped detectability frontier, not a universal multiplex
detector. Reconstruction with partial edge labels or known aggregate topology
\cite{Wu2022,Kaiser2024,VallesCatala2016} addresses a substantially more
informative observation regime.

\section{Conclusion}
\label{sec:conclusion}

For a multiplex projected onto physical nodes, a common physical initial law
and a kernel comparison yield a path-KL upper bound and a valid composite-null
testing lower bound. In two-layer hard-threshold circular geometry, boundary
shell counts and a common connected subgraph establish an unequal-degree
geometry-to-testing certificate. The exactly solvable double-five-cycle
benchmark has path KL $(T-1)[\log2-h((1+\rho)/2)]$ to $K_5$, but unknown-graph
consistent testing additionally requires $(T-1)(1-\rho)\to\infty$ alongside
$(T-1)\rho^2\to\infty$. The independent-redraw and frozen-layer limits expose
different statistical obstructions. The frozen obstruction is sharp:
when $(T-1)(1-\rho)\to b<\infty$, composite-null minimax sum risk tends
to $e^{-b/2}$. At the fixed-$K_5$ null, uncertainty over the cycle partition
instead produces a correlated six-score Gaussian local risk and a strict
efficiency loss relative to an observed partition. Coverage-gating the
mixture likelihood test transfers this local limit to the unknown-graph
null near independent redraw. Exact path enumeration and the trajectory
simulations in \cref{sec:experiments} support these benchmark mechanisms,
while revealing conservative finite-sample coverage constants. Fixed-level
optimal power is also characterized in both boundary windows.
The finite-horizon enumeration certifies exact rational risk bounds and yields
a computer-assisted proof that, under uniform physical initialization,
three moves are the shortest nontrivial composite experiment.
Fixed-level power simulations confirm both boundary limits using independent
calibration and evaluation batches, while retaining a visible finite-length
freezing bias at the largest tested $b$.
The finite discrimination advantage must be distinguished from the
vanishing-error consistency criterion. These results delimit what
can be inferred from a single trajectory; they do not recover physical
layer counts.

\begin{acknowledgments}
This research received no funding. Numerical jobs were run on
the high-performance computing platform of Beihang University.
\end{acknowledgments}

\section*{Data availability}
All reported numerical results are based on synthetic trajectory simulations
and exact rational enumerations. Simulation parameters, random seeds where
applicable, and exact verification specifications are detailed in
\cref{sec:experiments} and \cref{app:strata-t002-certificate}; simulation code
and rational certificate files are available from the author upon reasonable
request.

\section*{Conflict of interest}
The author declares no competing interests.

\section*{Use of artificial intelligence tools}
Artificial intelligence tools were used to assist with mathematical derivation
exploration, numerical script development, literature comparison, and
manuscript drafting and editing. The author takes full responsibility for the
content of the manuscript.

\bibliographystyle{apsrev4-2}
\bibliography{references}

\appendix
\crefalias{section}{appendix}
\section{Proofs for observational equivalence}
\label{app:equivalence-proofs}

\subsection{Proof of \cref{prop:equivalence}}

\begin{proof}
Assume first that \eqref{eq:strong-lumpability} holds.  Summing the supra-chain
transition probabilities from any $(i,\ell)$ into block $B_j$ gives the common
quantity $Q(i,j)$.  The strong-lumpability theorem therefore makes the physical
projection a first-order Markov chain with kernel $Q$, independently of the
conditional hidden-layer initial law.  The four stated support and row
conditions construct a connected undirected unweighted graph with adjacency
$A_{ij}=\mathbf{1}\{Q(i,j)>0\}$ and show that $Q(i,j)=A_{ij}/d_i$.

Conversely, suppose that every hidden-layer initial law projects to the same
SRW kernel.  Initialize the supra-chain at $(i,\ell)$ and at $(i,\ell')$ in two
separate experiments.  Equality of the one-step physical laws gives
$r_{i\ell}(j)=r_{i\ell'}(j)$ for all indices, which is
\eqref{eq:strong-lumpability}.  The common kernel inherits the zero diagonal,
symmetric support, row equiprobability, and connected support of the target UU
graph.
\end{proof}

\subsection{Proof of \cref{prop:c5-counterexample}}

\begin{proof}
Each layer gives probability $1/2$ to each of its two neighbors.  The two
five-cycles partition the four possible outgoing edges at every node.  Equal
independent layer redrawing therefore assigns probability
$(1/2)(1/2)=1/4$ to each of the other four nodes, independently of the current
hidden layer.  This is the SRW kernel on $K_5$.
\end{proof}

\subsection{Proof of \cref{cor:regular-factorization}}

\begin{proof}
Let $G^{(1)},\ldots,G^{(K)}$ be connected spanning $d$-regular layer graphs
forming an edge-disjoint factorization of a connected $D$-regular graph $G$.
Counting edges incident to any node gives $D=Kd$.  With independent layer
redrawing at equal weights $R_{\ell m}=1/K=d/D$, the projected one-step kernel
\eqref{eq:projected-kernel} satisfies
\[
  r_{i\ell}(j)
  =\sum_{m=1}^{K}\frac{1}{K}\frac{A^{(m)}_{ij}}{d}
  =\frac{1}{D}\sum_{m=1}^{K}A^{(m)}_{ij}
  =\frac{A_{ij}}{D}
  =Q_G(i,j),
\]
independently of $\ell$.  By \cref{prop:equivalence}, the projected process is
observationally equivalent to the SRW on $G$.
\end{proof}

\section{Finite rational certificate for the known-partition three-step test}
\label{app:strata-t002-certificate}

\subsection{All connected affine graph orbits}
A graph mask uses ten bits, from least to most significant, in lexicographic
edge order ($01$, $02$, $03$, $04$, $12$, $13$, $14$, $23$, $24$, $34$).
The representative is the smallest integer mask in its affine orbit.
The sizes in \cref{tab:strata-t002-orbits} sum to 728.
Only masks 367 and 1023 attain $443/888$: their orbits are
$\mathcal H$ (ten graphs) and $K_5$ (one graph).
This is a finite classification, not a general-network bound.

\begin{table*}[tbp]
\caption{All 49 affine graph-orbit representatives and their exact null
expectations. The two blocks are independent continuations of one list,
not paired graph comparisons.}
\label{tab:strata-t002-orbits}
\centering\small
\begin{tabular}{@{}rrc@{\qquad}rrc@{}}
\toprule
Mask & Orbit size & $\mathbb E_{Q_G}[\phi]$ &
Mask & Orbit size & $\mathbb E_{Q_G}[\phi]$\\
\midrule
15 & 5 & $329/1110$ & 188 & 20 & $1783/4440$ \\
29 & 20 & $1139/3330$ & 189 & 20 & $1393/2997$ \\
30 & 20 & $307/1110$ & 190 & 20 & $12067/29970$ \\
31 & 20 & $883/2220$ & 191 & 20 & $13387/29970$ \\
58 & 20 & $1/5$ & 207 & 5 & $155/444$ \\
59 & 20 & $671/1998$ & 220 & 10 & $155/444$ \\
60 & 10 & $155/444$ & 221 & 20 & $16631/39960$ \\
61 & 10 & $2284/4995$ & 222 & 20 & $1882/4995$ \\
62 & 20 & $509/1332$ & 223 & 20 & $1675/3996$ \\
63 & 20 & $11981/26640$ & 249 & 10 & $2101/4440$ \\
71 & 20 & $88/333$ & 251 & 10 & $704/1665$ \\
79 & 10 & $1433/4440$ & 252 & 10 & $9041/19980$ \\
86 & 20 & $331/1110$ & 253 & 20 & $9629/19980$ \\
87 & 20 & $1768/4995$ & 254 & 20 & $82/185$ \\
94 & 20 & $2027/6660$ & 255 & 20 & $73841/159840$ \\
95 & 20 & $561/1480$ & 358 & 2 & $55/111$ \\
102 & 10 & $439/1110$ & 359 & 10 & $4819/9990$ \\
103 & 10 & $382/999$ & 367 & 10 & $443/888$ \\
110 & 20 & $5477/13320$ & 382 & 10 & $6856/14985$ \\
111 & 20 & $5633/13320$ & 383 & 10 & $13193/26640$ \\
126 & 10 & $4091/9990$ & 495 & 10 & $6973/14985$ \\
127 & 10 & $1991/4440$ & 509 & 5 & $967/1998$ \\
185 & 20 & $1111/2664$ & 511 & 10 & $7795/15984$ \\
186 & 20 & $1957/6660$ & 1023 & 1 & $443/888$ \\
187 & 20 & $1150/2997$ &  & &  \\
\bottomrule
\end{tabular}
\end{table*}

\subsection{Complete grouped path-sign certificate}
Every path with consecutive vertices distinct has $Q_{K_5}(x)=1/320$.
With $t$ from \eqref{eq:strata-t002-mixture}, write
\[
 P_\rho(x)-Q_\rho^\star(x)=\rho(u+v\rho).
\]
The twelve rows of \cref{tab:strata-t002-signs} merge paths having
the same exact certificate values. These groups need not coincide
with affine path orbits or coarse color-pattern classes.
Their multiplicities sum to 320.
For $\phi=1$ require $u+v\rho\ge0$, for $\phi=0$ require
$u+v\rho\le0$, and for $\phi=109/111$ require equality.
For $\rho>0$ their common feasible interval is $[1/18,12/31]$.
At $\rho=0$ all differences vanish separately.
Intersecting with $0\le t\le1$ gives the nonzero interval
$[1/18,\sqrt{82/45}-1]$; the isolated zero point does not extend
this interval through $(0,1/18)$.

\begin{table*}[tbp]
\caption{Exact grouped likelihood-sign rows, with coefficients $u,v$
defined by $P_\rho-Q_\rho^\star=\rho(u+v\rho)$ for each path in a group.}
\label{tab:strata-t002-signs}
\centering\small
\begin{tabular}{@{}crcccc@{}}
\toprule
Representative path & Count & $\phi$ & $\overline Q_{\mathcal H}(x)$ & $u$ & $v$\\
\midrule
$(0,1,0,1)$ & 20 & $0$ & $11/1728$ & $-29/17760$ & $-29/35520$ \\
$(0,1,0,2)$ & 20 & $1$ & $13/4800$ & $3/2960$ & $-31/11840$ \\
$(0,1,0,3)$ & 20 & $1$ & $101/43200$ & $17/8880$ & $-77/35520$ \\
$(0,1,0,4)$ & 20 & $0$ & $251/43200$ & $-1/3552$ & $-1/7104$ \\
$(0,1,2,0)$ & 60 & $1$ & $1/450$ & $13/5920$ & $-3/1480$ \\
$(0,1,2,1)$ & 20 & $109/111$ & $41/7200$ & $0$ & $0$ \\
$(0,1,2,3)$ & 20 & $1$ & $37/7200$ & $1/740$ & $1/1480$ \\
$(0,1,2,4)$ & 20 & $1$ & $1/400$ & $9/5920$ & $-7/2960$ \\
$(0,1,3,1)$ & 40 & $0$ & $11/3600$ & $1/5920$ & $-9/2960$ \\
$(0,1,3,2)$ & 40 & $0$ & $1/720$ & $-3/1480$ & $31/5920$ \\
$(0,1,4,0)$ & 20 & $0$ & $1/450$ & $-3/740$ & $5/1184$ \\
$(0,1,4,3)$ & 20 & $0$ & $1/600$ & $-1/370$ & $29/5920$ \\
\bottomrule
\end{tabular}
\end{table*}

\end{document}